\documentclass[twoside,english,nofootinbib,preprintnumbers,aps,onecolumn,notitlepage]{revtex4-2}
\usepackage{euscript}
\usepackage{amsthm}
\usepackage{graphicx}
\usepackage{amsfonts}
\usepackage{amsmath}
\usepackage{amssymb}
\usepackage{mathtools}
\usepackage{fancyhdr}
\usepackage{epsfig}
\usepackage{color}
\usepackage[dvipsnames]{xcolor}
\usepackage{esint}
\usepackage{soul}
\usepackage{calc}
\usepackage{enumerate}
\usepackage[title]{appendix}
\usepackage{enumitem}
\usepackage{afterpage}
\usepackage{physics}
\usepackage[papersize={8.5in,11in}]{geometry}

\allowdisplaybreaks

\begin{document}
\title{Exact equivalence of mass-quadrupole energy fluxes \\  on the cosmological horizon and at future infinity}
\author{Denis Dobkowski-Ry{\l}ko}
	\email{Denis.Dobkowski-Rylko@ug.edu.pl}
 \affiliation{Institute of Theoretical Physics and Astrophysics, Faculty of Mathematics, Physics and Informatics, University of Gdansk, Wita Stwosza 57, 80-308, Gdańsk, Poland}

\author{Adam Szereszewski}
	\email{Adam.Szereszewski@fuw.edu.pl}
	\affiliation{Faculty of Physics, University of Warsaw, ul. Pasteura 5, 02-093 Warsaw, Poland}

\begin{abstract}
We derive the quadrupole formula for gravitational radiation crossing the
cosmological horizon of a compact source in de Sitter spacetime, complete at leading order in the velocity of the source and valid to all orders in the Hubble parameter $H$, extending our previous
result, which was valid only to linear order in $H$.
We compare it with the two other quadrupole formulas available for a positive cosmological
constant: the one of Hoque and Virmani, also evaluated on the cosmological horizon, and the one
of Ashtekar, Bonga and Kesavan, evaluated at future spacelike infinity $\mathcal{I}^+$ of de Sitter spacetime. The comparison is restricted to the mass quadrupole, since the pressure contributions are suppressed by $\text{v}^2$, where $\text{v}$ is the velocity of the source, and a consistent treatment of them would require going beyond leading order in $\text{v}$. Although the three derivations use
different surfaces, gauges and projections, and lead to different integrands, we show that
the corresponding instantaneous powers differ only by total time derivatives, so that all
three yield exactly the same total radiated energy, to all orders in $H$. In particular, at
quadrupole order the non-local transverse-traceless (TT) part  of Ashtekar, Bonga
and Kesavan and the local transverse-traceless (tt) projection used by Hoque and Virmani give the same total radiated energy,
which explains the agreement observed previously for binary systems. Finally, we show that the power radiated by a circular binary follows from these formulas in a few lines, reproducing the
result of Bonga and Hazboun.
\end{abstract}

\date{\today}

\maketitle

\section{Introduction}

The problem of gravitational radiation in spacetimes with a positive cosmological constant has
a long history, dating back to Penrose's observation that for $\Lambda>0$ the conformal boundary
$\mathcal I^+$ is spacelike rather than null~\cite{Penrose}. Consequently, the Bondi--Sachs--Penrose
framework for asymptotically flat spacetimes cannot be applied directly. A systematic way around
this difficulty was developed by Ashtekar, Bonga and Kesavan (ABK)~\cite{ABK1, ABK2, ABK3}, and the present paper builds most directly upon their foundation. One of their most remarkable results is a generalized quadrupole
formula for the energy flux through future infinity $\mathcal I^+$~\cite{ABK3}. The authors
emphasize that their expression explicitly captures the radiative degrees of freedom of a
time-dependent source, as it relies on the transverse-traceless (TT) part of the tensor
appearing in the formula~\cite{ABK3, AB}. In practice, however, this reliance makes the formula computationally inconvenient: extracting the TT part of the quadrupole moments is a
non-local procedure, and even for a simple binary system on a circular orbit, it has
proven to be highly non-trivial~\cite{BH}.

Other approaches to the energy radiated by a time-dependent compact source have also been
developed. In particular, the cosmological horizon has been proposed as a natural de Sitter counterpart to the null boundary used in radiation theory in
Minkowski spacetime. Accordingly, two quadrupole formulas on the cosmological horizon have been
derived: one by Hoque and Virmani (HV)~\cite{HV}, utilizing the symplectic current and the local
tt projection, and another by Dobkowski-Ry\l{}ko and Lewandowski (DRL)~\cite{DRL1}, based on the
energy flux through a null surface~\cite{CFP}.  The latter, however, was originally obtained only to first order in the Hubble parameter
$H$. The mass-quadrupole contribution to the total energy radiated through the horizon was
subsequently obtained to all orders in $H$ in~\cite{Trzebiatowski}, where the time components of
the perturbation were derived from the spatial ones by integrating the gauge conditions; that work,
however, did not address the expansion of the horizon, the instantaneous power, or the comparison
with the other approaches.

Alongside these developments, significant progress has been made in incorporating the cosmological constant into broader asymptotic frameworks. Asymptotic symmetries and charges in de Sitter spacetime have been extensively analyzed~\cite{KL2, ANS, CFR1, PST}, while charges and fluxes have been investigated on cosmological~\cite{DG}, black hole~\cite{DGGP}, and non-expanding horizons~\cite{AKKL1, AKKL2}. An analysis of the conformal Einstein equations with $\Lambda>0$ was carried out in~\cite{HKP} using the Wald--Zoupas formalism~\cite{WZ}, deriving the fall-off conditions compatible
with a non-zero symplectic flux through $\mathcal I^+$ and emphasizing the role of the
Gibbons--Hawking boundary term. Furthermore, time-dependent compact sources on de Sitter background were studied
in~\cite{Hoque1}, where an effective gravitational stress tensor---constructed via Isaacson's
prescription for short-wavelength sources---yielded an energy flux consistent with the ABK
result~\cite{ABK3} at a coarse-grained level; within that framework, the total flux through the
cosmological horizon was shown to equal the total flux through $\mathcal I^+$~\cite{Hoque1}.

Recent work has also successfully mapped these formalisms across different gauges. The linearized ABK solutions, originally obtained in a generalized Lorentz gauge, were
rederived in Bondi gauge in~\cite{CHK}, incorporating odd-parity current quadrupole moments  and analyzing the displacement memory effect. These authors subsequently derived
the flux-balance laws associated with all $SO(1,4)$ background symmetries---dilatations, rotations, spatial translations and cosmological boosts---in terms of the even and odd quadrupole moments~\cite{CHK2}, comparing two distinct proposals for the energy flux and
recovering the Poincar\'e flux-balance laws in the flat limit. 

These results complement other treatments of gravitational radiation in de Sitter spacetime, including the Bondi--Sachs perturbation theory of Bonga \emph{et al.}~\cite{BBP} and the master variable formalism of Loganayagam and Shetye~\cite{LS}. Detailed analyses of the asymptotic structure in partial Bondi gauge~\cite{GZ} and extensions of the multipolar expansion beyond quadrupolar order---capturing octupolar radiation and the cosmological tail~\cite{HSV, SV}---further underscore the rapid theoretical progress in this domain.

On the side of applications, the energy radiated by binary systems has been computed for
circular~\cite{BH}, elliptic~\cite{HA} and hyperbolic~\cite{BJT} orbits. In all cases, the $\Lambda$-induced corrections turn out to be negligible for astrophysical
sources. Beyond the averaged, short-wavelength framework of~\cite{Hoque1}, however, the energy fluxes obtained in
the different approaches have so far been compared only for specific sources, or only to first order
in $H$~\cite{DRL2}, and no exact comparison of the instantaneous powers has been available. Moreover, the striking agreement between the TT part and the tt projection observed for binary systems~\cite{BH, HA} has remained unexplained.

In this paper,  we provide such a comparison. We derive the quadrupole formula on the cosmological horizon, complete at leading order in the
velocity of the source and valid to all orders in $H$
within linearized theory. The key
ingredients are the contributions of the vector and scalar parts of the perturbation, which enter
the shear of the horizon through the gauge vector, and the Raychaudhuri equation, which shows that
the expansion vanishes at linear order. For the mass quadrupole, the resulting horizon field takes a strikingly simple local form,
differing from the ABK radiation field at $\mathcal I^+$ only by the sign of $H$, and the total energy
agrees with that of~\cite{Trzebiatowski}. We show that our formula, the ABK formula and the HV
formula yield the same total radiated energy in the mass sector, while the instantaneous powers
differ only by a total time derivative. Furthermore, we show that at quadrupole order the non-local TT notion and the local tt
projection yield the same total radiated energy for any compact source. This explains the
agreement between the results of~\cite{BH} and~\cite{HA}, and allows the power radiated by a
circular binary to be derived in a few lines.

The paper is organized as follows. Section~\ref{sec:prelim} briefly reviews the solution of the
linearized Einstein equations with a positive cosmological constant, following de Vega
\emph{et al.}~\cite{Vega} and ABK~\cite{ABK3}, and expresses it in terms of the quadrupole moments of
the source. In Section~\ref{sec:DRL}, we fix the gauge on the cosmological horizon, show by means of
the Raychaudhuri equation that the expansion vanishes at linear order, and derive the quadrupole formula at leading order in the velocity and to all orders in $H$, which we refer to as the DRLS formula, including the contributions of the vector and scalar
parts of the perturbation through the gauge vector. Section~\ref{sec:comparison} compares this result
with the ABK and HV formulas, proves the equality of the total radiated energies in the mass
sector, explains why the pressure contributions lie beyond the accuracy of the approximation, and
clarifies the relationship between the TT and tt notions. Section~\ref{sec:power} compares the
instantaneous powers and applies our formalism to the circular binary considered in~\cite{BH}.
Our conclusions are presented in Section~\ref{sec:summary}. Technical details, namely the late-time
stationarity of the perturbation and the angular integral of the TT projector, are collected in the Appendix.

\section{Preliminaries}\label{sec:prelim}
In this section 
we review the solution of the linearized Einstein equations with a positive
cosmological constant sourced by a first-order matter perturbation, following de Vega
\emph{et al.}~\cite{Vega} and ABK~\cite{ABK3}. We state the assumptions used in the subsequent
computations and express the solution in terms of the mass and pressure quadrupole moments. This part is
common to all three generalizations of the quadrupole formula considered in this paper.

Throughout, we use units $c=G=1$, and the following index conventions:
\begin{itemize}
\item spacetime tensors carry lower-case Greek indices $\alpha,\beta,\gamma,\ldots$;
\item tensors on the cosmological slices $\eta=\text{const}$ and cosmological horizon $\mathcal{H}$ carry lower-case Latin indices
$a,b,c,\ldots$;
\item tensors on the two-dimensional space $S$ of null generators of the cosmological horizon $\mathcal H$ carry
upper-case Latin indices $A,B,C,\ldots$.
\end{itemize}

\begin{figure}
    \centering
    \includegraphics[width=0.5\linewidth]{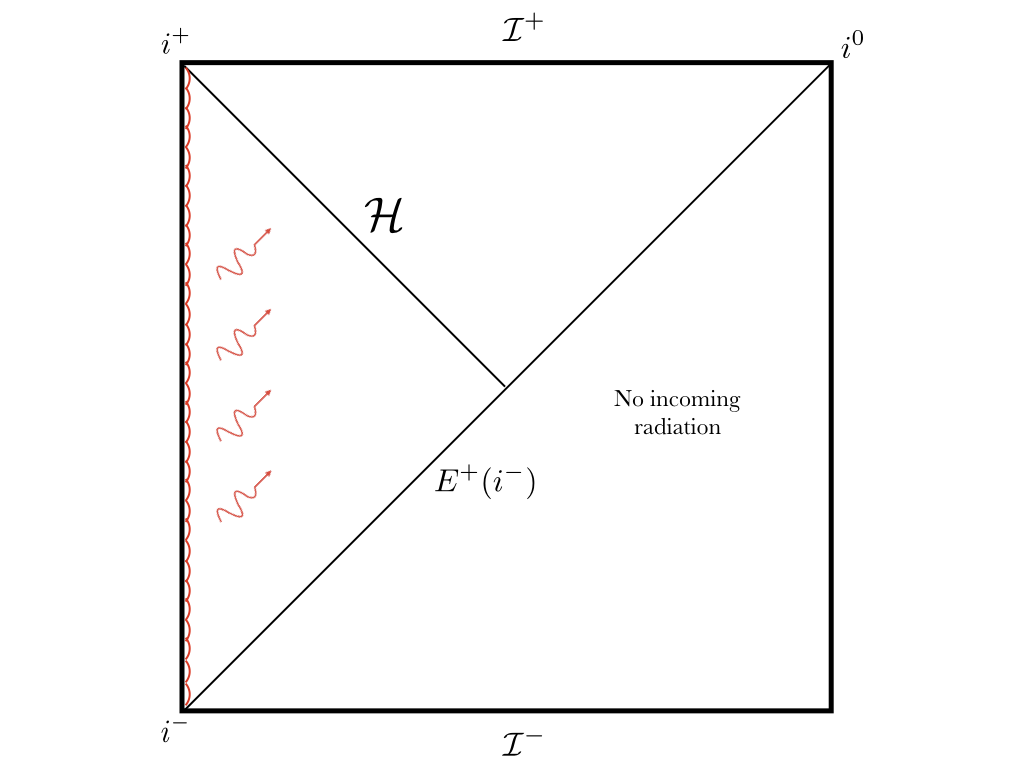}
    \caption{A compact source radiating gravitational waves in de Sitter spacetime. Its causal
    future is contained in the future Poincar\'e patch, the triangle with vertices $i^-$, $i^0$
    and $i^+$. We assume that there is no incoming radiation across the past boundary $E^+(i^-)$
    of the future Poincar\'e patch, the future event horizon of $i^-$. $\mathcal H$ denotes the
    cosmological horizon.}
    \label{pdiag}
\end{figure}

Consider a compact, time-dependent matter source in de Sitter spacetime that emits energy in the
form of gravitational waves. The conformal diagram of the spacetime under consideration is shown
in Fig.~\ref{pdiag}. The causal future of the source is contained in the future Poincar\'e patch,
the upper-left triangle in the diagram, on which the de Sitter metric $\bar g_{\alpha\beta}$ takes the
conformally flat form
\begin{align}\label{etametric}
\bar g_{\alpha\beta}\,dx^{\alpha}dx^\beta
=a^2(\eta)\,\mathring g_{\alpha\beta}\,dx^{\alpha}dx^\beta
=\frac{1}{H^2\eta^2}\big(-d\eta^2+dx^2+dy^2+dz^2\big),
\end{align}
where $\eta\in(-\infty,0)$ is the conformal time, $a(\eta)=-1/(H\eta)$ is the scale factor,
$\mathring g_{\alpha\beta}$ is the Minkowski metric, $H:=\sqrt{\Lambda/3}$ is the Hubble parameter and $\Lambda>0$
is the cosmological constant. Future infinity $\mathcal I^+$ corresponds to $\eta\to0^-$. In these
coordinates, the cosmological horizon $\mathcal H$ of an observer at the origin $r=0$, with
$r^2=x^2+y^2+z^2$, is the null surface $\eta+r=0$.

The spacetime metric satisfies the Einstein equations
\begin{align}\label{EE}
G_{\alpha\beta}+\Lambda g_{\alpha\beta}=8\pi T_{\alpha\beta}.
\end{align}
We expand it around the de Sitter metric, which solves~\eqref{EE} with $T_{\alpha\beta}=0$,
\begin{align}
g_{\alpha\beta}=\bar g_{\alpha\beta}+\epsilon\,\gamma_{\alpha\beta},
\end{align}
where $\epsilon$ is a smallness parameter, and assume that the stress-energy tensor $T_{\alpha\beta}$ of the
source is of first order in $\epsilon$. As in radiation theory in Minkowski spacetime, it is
convenient to work with the trace-reversed perturbation
\begin{align}
\bar\gamma_{\alpha\beta}:=\gamma_{\alpha\beta}-\tfrac12\,\bar g_{\alpha\beta}\,\gamma,
\qquad \gamma:=\bar g^{\alpha\beta}\gamma_{\alpha\beta},
\end{align}
so that $\bar\gamma:=\bar g^{\alpha\beta}\bar\gamma_{\alpha\beta}=-\gamma$. To first order, Eqs.~\eqref{EE} reduce to the
linearized Einstein equations for $\bar\gamma_{\alpha\beta}$,
\begin{align}\label{LEE}
\bar\Box\bar\gamma_{\alpha\beta}-2\bar\nabla_{(\alpha}\bar\nabla^\mu\bar\gamma_{\beta)\mu}
+\bar g_{\alpha\beta}\bar\nabla^\mu\bar\nabla^\nu\bar\gamma_{\mu\nu}
-\tfrac{2}{3}\Lambda\big(\bar\gamma_{\alpha\beta}-\bar g_{\alpha\beta}\bar\gamma\big)
=-16\pi T_{\alpha\beta},
\end{align}
where $\bar\nabla$ and $\bar\Box$ denote the covariant derivative and the d'Alembertian of $\bar g_{\alpha\beta}$.

Following~\cite{ABK3}, we introduce the vector field $\eta^\alpha$ normal to the slices
$\eta=\text{const}$ and normalized by
\begin{align}
\eta^\alpha\bar\nabla_\alpha\eta=1,
\end{align}
and impose the gauge condition 
\begin{align}\label{gauge1}
\bar\nabla^\alpha\bar\gamma_{\alpha\beta}=-2H\,n^\alpha\bar\gamma_{\alpha\beta},
\end{align}
where $n^\alpha:=-H\eta\,\eta^\alpha$ is the future-directed unit normal to these slices. It is
convenient to work with the rescaled trace-reversed perturbation
$\bar\chi_{\alpha\beta}:=H^2\eta^2\,\bar\gamma_{\alpha\beta}$, and to decompose it, together with
the stress-energy tensor, into components along and orthogonal to $\eta^\alpha$:
\begin{align}
\tilde\chi&:=\big(\eta^\alpha\eta^\beta+\mathring q^{\alpha\beta}\big)\bar\chi_{\alpha\beta}, &
\chi_\alpha&:=\eta^\sigma\mathring q_\alpha{}^\beta\,\bar\chi_{\beta\sigma}, &
\chi_{\alpha\beta}&:=\mathring q_\alpha{}^\mu\mathring q_\beta{}^\nu\,\bar\chi_{\mu\nu},\\
\tilde{\mathcal T}&:=\big(\eta^\alpha\eta^\beta+\mathring q^{\alpha\beta}\big)T_{\alpha\beta}, &
\mathcal T_\alpha&:=\eta^\sigma\mathring q_\alpha{}^\beta\,T_{\beta\sigma}, &
\mathcal T_{\alpha\beta}&:=\mathring q_\alpha{}^\mu\mathring q_\beta{}^\nu\,T_{\mu\nu},
\end{align}
where $\mathring q^{\alpha\beta}$ is the flat spatial metric induced by $\mathring g_{\alpha\beta}$
on the slices $\eta=\text{const}$. Since $\chi_\alpha$, $\chi_{\alpha\beta}$, $\mathcal T_\alpha$
and $\mathcal T_{\alpha\beta}$ are tangent to the slices, from now on we denote them with Latin
indices, $\chi_a$, $\chi_{ab}$, $\mathcal T_a$ and $\mathcal T_{ab}$. With no incoming radiation
across $E^+(i^-)$, the retarded solutions of~\eqref{LEE} are
\begin{align}
\tilde\chi(\eta,\vec x)&=4\eta\int\frac{d^3 x'}{|\vec x-\vec x'|}\,
\frac{1}{\eta_{\rm Ret}}\,\tilde{\mathcal T}(\eta_{\rm Ret},\vec x'),\label{exactsolution1}\\
\chi_a(\eta,\vec x)&=4\eta\int\frac{d^3 x'}{|\vec x-\vec x'|}\,
\frac{1}{\eta_{\rm Ret}}\,\mathcal T_a(\eta_{\rm Ret},\vec x'),\label{exactsolution2}\\
\chi_{ab}(\eta,\vec x)&=4\int\frac{d^3 x'}{|\vec x-\vec x'|}\,\mathcal T_{ab}(\eta_{\rm Ret},\vec x')
+4\int d^3 x'\int_{-\infty}^{\eta_{\rm Ret}}\frac{d\eta'}{\eta'}\,
\partial_{\eta'}\mathcal T_{ab}(\eta',\vec x'),\label{exactsolution}
\end{align}
where $\eta_{\rm Ret}:=\eta-|\vec x-\vec x'|$ is the retarded conformal time.

We assume that the radiating isolated system has the following properties:
\begin{itemize}
\item its physical size $D(\eta)$ is uniformly bounded, $D(\eta)\le D_0$, on all hypersurfaces
$\eta=\text{const}$, which we refer to as cosmological slices;
\item it is much smaller than the Hubble radius, $D_0\ll 1/H$;
\item it is stationary in the distant past and future, i.e.\ $\mathcal L_T T_{\alpha\beta}=0$
outside a finite interval of time, where $T^\alpha$ is the time-translation Killing field of the
de Sitter metric,
\begin{align}\label{Killing}
T=T^\alpha\partial_\alpha=-H\big(\eta\,\partial_\eta+x\,\partial_x+y\,\partial_y+z\,\partial_z\big);
\end{align}
\item there is no incoming radiation across the past boundary $E^+(i^-)$ of the future
Poincar\'e patch;
\item  its velocity is small, $\text{v}\ll1$.
\end{itemize}
Under these assumptions, the spatial components of the rescaled trace-reversed metric
perturbation take the form~\cite{ABK3}
\begin{align}\label{solutionRet}
\chi_{ab}(\eta,\vec x)={}&\frac{4}{r}\int d^3 x'\,\mathcal T_{ab}(\eta_{\rm ret},\vec x')
\left[1+\mathcal{O}\!\left(\frac{D_0}{\ell_\Lambda}\Big(1-\frac{\eta}{r}\Big)\right)+\mathcal{O}(\text{v})\right]\nonumber\\
&+4\int d^3 x'\int_{-\infty}^{\eta_{\rm ret}}\frac{d\eta'}{\eta'}\,
\partial_{\eta'}\mathcal T_{ab}(\eta',\vec x'),
\end{align}
where $\eta_{\rm ret}:=\eta-r$, $r:=|\vec x|$ and $\ell_\Lambda=1/H$. In what follows we neglect
the corrections of order $D_0/\ell_\Lambda$ and $\text{v}$; see~\cite{ABK3} for details.

The mass and pressure quadrupole moments are defined as
\begin{align}
Q_{ab}^{(\rho)}(\eta)&:=\int_\Sigma d^3V\,\rho(\eta)\,\bar x_a\bar x_b,\label{massquadrupolemoment}\\
Q_{ab}^{(p)}(\eta)&:=\int_\Sigma d^3V\,\big(p_{(1)}(\eta)+p_{(2)}(\eta)+p_{(3)}(\eta)\big)\,\bar x_a\bar x_b,
\label{pressurequadrupolemoment}
\end{align}
where $\Sigma$ is the cosmological slice $\eta=\text{const}$, $d^3V$ is the proper volume element
and $\bar x_a:=a(\eta)\,x_a=-\tfrac{1}{H\eta}\,x_a$ are the physical (proper) Cartesian
coordinates. The energy density $\rho$ and pressure $p_{(c)}$ are defined as
\begin{align}
\rho=T_{\alpha\beta}\,n^\alpha n^\beta,\qquad
p_{(c)}=a^{2}\,T^{\alpha\beta}\,\partial_\alpha x_c\,\partial_\beta x_c
=a^{-2}\,T_{cc}\quad\text{(no summation over $c$)}.
\end{align}
As in Minkowski spacetime, the retarded solution~\eqref{solutionRet} can be expressed in terms of
these moments~\cite{ABK3}:
\begin{align}\label{chiQ}
\chi_{ab}&=-\frac{2H}{r}\,\eta_{\rm ret}\Big[\ddot Q_{ab}^{(\rho)}+2H\dot Q_{ab}^{(\rho)}
+H\dot Q_{ab}^{(p)}+2H^2Q_{ab}^{(p)}\Big](\eta_{\rm ret})\nonumber\\
&\quad-2H\int_{-\infty}^{\eta_{\rm ret}}\frac{d\eta'}{\eta'}\,\partial_{\eta'}
\Big(\eta'\Big[\ddot Q_{ab}^{(\rho)}+2H\dot Q_{ab}^{(\rho)}+H\dot Q_{ab}^{(p)}
+2H^2Q_{ab}^{(p)}\Big](\eta')\Big),
\end{align}
where a dot denotes the Lie derivative along the time-translation Killing field,
\begin{align}
\dot Q_{ab}^{(i)}:=\mathcal L_T\,Q_{ab}^{(i)}.
\end{align}
The first term in~\eqref{chiQ} is the analogue of the flat-space result, with additional factor
$-H\eta_{\rm ret}=1/a(\eta_{\rm ret})$ accounting for the expansion, while the second term is the
tail contribution, which has no counterpart in Minkowski spacetime. One can integrate expression~(\ref{chiQ}) and the result yields
\begin{align}
    \chi_{ab}\hat =&2H^3\bigg(4\eta^2[\partial^2_\eta Q_{ab}^{(\rho)}]({\eta_\text{ret}})+4\eta[\partial_\eta Q_{ab}^{(\rho)}]({\eta_\text{ret}})-2 [Q_{ab}^{(\rho)}]({\eta_\text{ret}})-2\eta[\partial_\eta Q_{ab}^{(p)}]({\eta_\text{ret}})+[Q_{ab}^{(p)}]({\eta_\text{ret}})\bigg)\nonumber\\
    &+2H^3\bigg[2 Q_{ab}^{(\rho)}- Q_{ab}^{(p)}\bigg](-\infty),
\end{align}
where, here and in what follows, $\hat=$ denotes equalities that hold on $\mathcal H$.

Finally, in some situations it is convenient to replace the conformal time $\eta$ by the cosmic time $t$, defined by
\begin{align}\label{propertime}
\eta=-\frac{e^{-Ht}}{H},\qquad a(t)=e^{Ht}.
\end{align}
In the coordinates $(t,x^a)$, with $x^a$ the comoving Cartesian coordinates, the time-translation
Killing field~\eqref{Killing} reads
\begin{align}
T^\alpha\partial_\alpha=\partial_t-H\,x^a\partial_a .
\end{align}
Accordingly, we define the retarded time $t_{\rm ret}$ by
$\eta_{\rm ret}=-e^{-Ht_{\rm ret}}/H$. In comoving Cartesian components,
\begin{align}\label{LTpartial}
\mathcal L_T\,Q_{ab}=\big(\partial_t-2H\big)\,Q_{ab}.
\end{align}
 Note that on $\mathcal H$ the retarded time differs from $t$ only by a constant,
$t_{\rm ret}\hat =t-H^{-1}\ln2$, so that along the generators $\frac{d}{dt}F(t_{\rm ret})=F'(t_{\rm ret})$ for any
function $F$.

\section{Quadrupole formula on the cosmological horizon}\label{sec:DRL}

Following~\cite{DRL1}, we compute the energy flux through the cosmological horizon using the
general formula for the flux through a null surface derived by Chandrasekaran, Flanagan and
Prabhu~\cite{CFP}. Applied to the cosmological horizon $\mathcal H$ and to the time-translation
Killing field $T^\alpha$, which is null and tangent to $\mathcal H$, it reads
\begin{align}\label{energy0}
E_T=\frac{1}{8\pi}\int_{\mathcal H}d^3V\,\Big(\sigma_{AB}\sigma^{AB}-\tfrac12\Theta^2\Big),
\end{align}
where $\sigma_{AB}$ and $\Theta$ are the shear and the expansion of $T^\alpha$, and $d^3V$ is the
volume element on $\mathcal H$ adapted to $T^\alpha$.

\subsection{Gauge fixing on the horizon}

For~\eqref{energy0} to apply, the surface $\eta+r=0$, i.e.\ the unperturbed cosmological horizon,
must be null with respect to the perturbed metric, with $T^\alpha$ as its null generator. We therefore
work with the gauge-transformed perturbation
\begin{align}
\tilde\gamma_{\alpha\beta}:=\gamma_{\alpha\beta}+\mathcal L_\xi\bar g_{\alpha\beta},
\end{align}
where the vector field $\xi^\alpha$ is chosen such that
\begin{align}\label{gaugeForNull}
T^\mu\tilde\gamma_{\mu a}\,\hat=\,0,
\end{align}
with $a$ an index on $\mathcal H$, i.e.\ $T^\mu\tilde\gamma_{\mu\nu}X^\nu\hat=0$ for all $X^\nu$ tangent to $\mathcal H$. This ensures that the surface $\eta+r=0$ is null with respect to
the perturbed metric and that $T^\alpha$ remains normal to it. The perturbed metric,
\begin{align}
\tilde g_{\alpha\beta}:=\bar g_{\alpha\beta}+\epsilon \tilde\gamma_{\alpha\beta}=g_{\alpha\beta}+\epsilon\mathcal L_\xi\bar g_{\alpha\beta},
\end{align}
is related to $g_{\alpha\beta}$ by the infinitesimal diffeomorphism generated by $\xi^\alpha$, and therefore describes
the same perturbed spacetime to first order.

It is convenient to use the null coordinates
\begin{align}
u:=\eta-r,\qquad v:=\eta+r,
\end{align}
in which the cosmological horizon $\mathcal{H}$ is the surface $v=0$.
On $\mathcal H$ we have $u=2\eta$,
and the Killing field~\eqref{Killing} reduces to
\begin{align}
T^\mu\partial_\mu\,\hat=\,-Hu\,\partial_u .
\end{align}
Explicitly, gauge conditions~(\ref{gaugeForNull}) read
\begin{align}\label{gaugeEqs}
&\gamma_{uu}+\mathcal L_\xi\bar g_{uu}
=\gamma_{uu}-\frac{4}{H^2u^2}\,\partial_u\xi^v\,\hat=\,0,\\ 
&\gamma_{uA}+\mathcal L_\xi\bar g_{uA}
=\gamma_{uA}+\frac{1}{H^2u^2}\big(u^2\mathring q_{AB}\partial_u\xi^B-2\partial_A\xi^v\big)\,\hat=\,0, \label{gaugeEqs1}
\end{align}
with $\mathring q_{AB}$ the unit sphere metric. Let
$\hat x^a:=x^a/r$ be the unit radial vector, $\chi:=\delta^{ab}\chi_{ab}$ and
$\chi_{\eta\eta}:=\eta^\alpha\eta^\beta\bar\chi_{\alpha\beta}=\tilde\chi-\chi$. In terms of these, the components of $\gamma_{ab}$ on $\mathcal H$ read
\begin{align}\label{gammaH}
\gamma_{uu}&\hat=\frac{1}{4H^2\eta^2}\Big(\chi_{\eta\eta}+\hat x^a\hat x^b\chi_{ab}-2\hat x^a\chi_a\Big),\nonumber\\
\gamma_{uA}&\hat=-\frac{1}{2H^2\eta}\Big(\partial_A\hat x^a\,\chi_a-\hat x^a\partial_A\hat x^b\,\chi_{ab}\Big),\\
\gamma_{AB}&\hat=\frac{1}{H^2}\Big(\partial_A\hat x^a\partial_B\hat x^b\,\chi_{ab}
-\tfrac12\,\mathring q_{AB}\,(\chi-\chi_{\eta\eta})\Big).\nonumber
\end{align}
System~\eqref{gaugeEqs}--\eqref{gaugeEqs1} constitutes a set of ordinary differential equations along the generators of $\mathcal H$. Their solution is
\begin{align}\label{xisol}
\xi^v \hat = -\frac{H^2}{4}\int_u^0 du'\,{u'}^2\gamma_{uu}+f(x^A),\quad 
\partial_u\xi^A \hat={\mathring q}^{AB}\left(\frac{2}{u^2}\partial_B \xi^v-H^2\gamma_{uB}\right).
\end{align}
Only $\partial_u\xi^A$ enters the angular components $T^\mu\partial_\mu\mathcal L_\xi\bar g_{AB}$,
so the integration constants of $\xi^A$  play no role. The integration
constant $f$ of $\xi^v$, on the other hand, is a residual gauge freedom: changing the upper limit
of the $u$-integral is equivalent to changing $f$. 

\subsection{Shear and expansion}
Since $T^\alpha$ is a Killing field of the background, its shear and expansion vanish at zeroth
order
\begin{align}\label{zerothShearExp}
    \sigma_{AB}^{(0)}=0, \qquad \Theta^{(0)}=0.
\end{align}
Moreover, its components do not depend on the coordinates $x^A$, so that
$\mathcal L_T\tilde\gamma_{AB}=T^\mu\partial_\mu\tilde\gamma_{AB}$. Hence, at linear order,
\begin{align}\label{shear}
\sigma_{AB}^{(1)}&\hat=\tfrac12\,T^\mu\partial_\mu\tilde\gamma_{AB}
-\tfrac14\,q_{AB}\,q^{CD}\,T^\mu\partial_\mu\tilde\gamma_{CD},\\
\Theta^{(1)}&\hat=\tfrac12\,q^{AB}\,T^\mu\partial_\mu\tilde\gamma_{AB},\label{expansion}
\end{align}
where $q_{AB}=H^{-2}\mathring q_{AB}$ is the metric induced on the cross-sections of $\mathcal H$, and
\begin{align}\label{g1}
\tilde\gamma_{AB}=\gamma_{AB}+\mathcal L_\xi\bar g_{AB}.
\end{align}

We now show that the expansion vanishes at linear order. The Raychaudhuri equation for the
generator $T^\mu$ of $\mathcal H$ reads
\begin{align}\label{Raychaudhuri}
T^\mu\partial_\mu\Theta=\kappa\,\Theta-\tfrac12\Theta^2-\sigma_{AB}\sigma^{AB}-R_{\mu\nu}T^\mu T^\nu,
\end{align}
where $\kappa$ is the surface gravity with respect to $T^\mu$. By~\eqref{zerothShearExp} the quadratic terms are of second order. Using the linearized Einstein equations,
\begin{align}
\big(R_{\mu\nu}T^\mu T^\nu\big)^{(1)}
=\Big(8\pi T_{\mu\nu}-4\pi\,\bar g^{\rho\sigma}T_{\rho\sigma}\,\bar g_{\mu\nu}+\Lambda\,\tilde\gamma_{\mu\nu}\Big)T^\mu T^\nu\hat=0,
\end{align}
since there is no matter on $\mathcal H$, $T^\mu$ is null with respect to $\bar g_{\mu\nu}$, and
$\tilde\gamma_{\mu\nu}T^\mu T^\nu\hat=0$ by the horizon gauge~\eqref{gaugeForNull}. With $\kappa=H$ and
$T^\mu\partial_\mu\hat=-Hu\,\partial_u$, Eq.~\eqref{Raychaudhuri} becomes $\partial_u\big(u\,\Theta^{(1)}\big)\hat=0$, so that
\begin{align}\label{Rsol}
\Theta^{(1)}\hat=\frac{c(x^A)}{u}\qquad\text{on all of }\mathcal H .
\end{align}

Next, we determine the function $c(x^A)$. Since the source is stationary outside a finite time
interval, $\mathcal L_TT_{\mu\nu}=0$, the retarded field is stationary at late times as well
(see Appendix~\ref{apA}; cf.\ \cite[Sec.~IV C]{ABK3}):
\begin{align}\label{stationarityGamma}
\mathcal L_T\gamma_{\mu\nu}\hat=0 .
\end{align}
In null coordinates this gives
\begin{align}
\partial_u\big(u^2\gamma_{uu}\big)\hat=\partial_u\big(u\gamma_{uA}\big)\hat=\partial_u\gamma_{AB}\hat=0 .
\end{align}
Hence, for a sufficiently late $u_l<0$ and all $u\in(u_l,0)$, the functions $u^2\gamma_{uu}$ and $u\gamma_{uA}$
are equal to their values at $u=u_l$, where the retarded field is smooth; they are therefore
bounded on the sphere, together with their angular derivatives. Moreover, $T^\mu\partial_\mu\gamma_{AB}\hat=0$,
so that at late times the expansion comes entirely from the gauge vector:
\begin{align}
\Theta^{(1)}\hat=\frac{H^2}{2}\,\mathring q^{AB}T^\mu\partial_\mu\mathcal L_\xi\bar g_{AB}
\hat=\frac{H^2}{2}\Big[-\frac{4}{Hu}\big(\mathring\Delta+2\big)\xi^v+2Hu^2\gamma_{uu}+2Hu\,\mathring D^A\gamma_{uA}\Big],
\end{align}
where we used~\eqref{xisol}, and $\mathring \Delta$ is the Laplacian and $\mathring D$ the covariant derivative with respect to the unit sphere metric $\mathring q_{AB}$. For the future-anchored gauge vector (a choice justified at the end of this subsection),
$\xi^v\hat=-\frac{H^2}{4}\int_u^0du'\,u'^2\gamma_{uu}$, i.e.\ $f=0$, the quotient $\xi^v/u$ is an average of
$u'^2\gamma_{uu}$ over $[u,0]$ and is therefore bounded as well. Hence $\Theta^{(1)}$ remains bounded as
$u\to0^-$. Since, by~\eqref{Rsol}, $c(x^A)/u$ is bounded only if $c=0$, we conclude that the expansion
vanishes at linear order on all of $\mathcal H$:
\begin{align}
\Theta^{(1)}\hat=0 .
\end{align}

Consequently, only the first-order shear contributes to the energy flux~\eqref{energy0}, and we
need only the trace-free part of $T^\mu\partial_\mu\tilde\gamma_{AB}$. Since a symmetric trace-free tensor
on the sphere has two independent components, it suffices to compute
\begin{align}
T^\mu\partial_\mu\tilde\gamma_{\theta\varphi}\qquad\text{and}\qquad
T^\mu\partial_\mu\tilde\gamma_{\theta\theta}-\frac{1}{\sin^2\theta}\,T^\mu\partial_\mu\tilde\gamma_{\varphi\varphi},
\end{align}
where $\theta$ and $\varphi$ are standard angular coordinates. In particular, all terms proportional to $\mathring q_{AB}$, and hence all isotropic contributions, drop
out of these combinations. The relevant terms read
\begin{align}\label{tf}
   T^\mu\partial_\mu\tilde \gamma_{\theta\varphi} \hat=&  -\frac{\eta} {H}\partial_\varphi\hat x^a\partial_\theta \hat x^b \frac{d}{d\eta}\hat\chi_{ ab}+ \frac{4H}{\eta}\mathring D_\theta \mathring D_\varphi\int_\eta^0 d\eta' ~ {\eta'}^{2} \gamma_{uu} \nonumber\\
    &+2H\eta\Big( \mathring D_\varphi \gamma_{u\theta}+\mathring D_\theta\gamma_{u\varphi} \Big), \\\label{tt-ff}
   T^\mu\partial_\mu \tilde \gamma_{\theta\theta} -\frac{1}{\sin^2\theta} T^\mu\partial_\mu \tilde \gamma_{\varphi\varphi} \hat = &-\frac{\eta}{H}\partial_\theta \hat x^a\partial_\theta \hat x^b \frac{d}{d\eta}\hat\chi_{ab}
+ \frac{\eta}{\sin^2\theta}\frac{1}{H}\partial_\varphi \hat x^a\partial_\varphi \hat x^b\frac{d}{d\eta}\hat\chi_{ab} \nonumber\\
&+\frac{4H}{\eta}(\partial^2_\theta -\cot\theta\partial_\theta- \frac{1}{\sin^2\theta}\partial_\varphi^2 )\int^0_\eta d\eta' ~ {\eta '}^{2} \gamma_{uu} \nonumber\\
&+{8H\eta}\left(\mathring D_{(A} \gamma_{B)u} \right)^\text{TF}_{\theta\theta},
\end{align}
where $\left(\mathring D_{(A} \gamma_{B)u} \right)^\text{TF}_{\theta\theta}$ is the $\theta\theta$-component of the trace-free part of $\mathring D_{(A} \gamma_{B)u}$. Here a hat denotes the restriction to $\mathcal H$, $\hat\chi_{ab}:=\chi_{ab}|_{\mathcal H}$.
On $\mathcal H$ the spatial components depend only on $\eta$, through $\eta_{\rm ret}=2\eta$,
so we write $d/d\eta$ instead of a partial derivative.

Note that choosing $f=0$ ensures that the expansion and the shear at linear order remain bounded;
otherwise they would grow as $e^{Ht}$ and the flux integral~\eqref{energy0} would diverge. This is
as it should be, since once the source stops radiating, the horizon settles down to a Killing horizon
with vanishing shear and expansion.

\subsection{Expressing $\tilde \chi$ and $\chi_a$ in terms of quadrupole moments}
Unlike in the approaches of ABK and HV, here we need not only the spatial part $\chi_{ab}$ of the
solution, but also $\tilde\chi$ and $\chi_a$. They enter $\gamma_{uu}$ and $\gamma_{uA}$, and hence, through the
gauge vector $\xi$ fixed on the cosmological horizon, the shear of $\mathcal H$. Since the retarded
solutions for $\tilde\chi$ and $\chi_a$ given by~\eqref{exactsolution1} and~\eqref{exactsolution2}, respectively, have the same form, it
suffices to expand one of them; the expansion of the other follows by replacing $\tilde{\mathcal T}$ by
$\mathcal T_a$, although different orders give the leading contribution in the two cases. Expanding
the dependence on $\vec x'$ through $|\vec x-\vec x'|$ up to second order, we obtain
\begin{align}\label{expan}
\tilde\chi(\eta,\vec x)={}&4\eta\int d^3 x'\,\frac{\tilde{\mathcal T}(\eta_{\rm Ret},\vec x')}{|\vec x-\vec x'|\,\eta_{\rm Ret}}\nonumber\\
={}&4\eta\int d^3 x'\,\Bigg[\frac{1}{r\eta_{\rm ret}}+\frac{x'\cdot \hat x}{r^2\eta_{\rm ret}}-\frac{ x' \cdot \hat {x}}{r\eta_{\rm ret}^2}
+\frac12x'^bx'^c\bigg(\delta_{bc}\,\frac{r-\eta_{\rm ret}}{r^3\eta_{\rm ret}^2}
+\hat x_b\hat x_c\,\frac{3\eta_{\rm ret}^2-3r\eta_{\rm ret}+2r^2}{r^3\eta_{\rm ret}^3}\bigg)\Bigg]\nonumber\\
&\times\Bigg[\tilde{\mathcal T}+\bigg(\hat x\cdot x'-\frac{ x'\cdot x'-(\hat x \cdot x')^2}{2r}\bigg)\partial_{\eta_{\rm ret}}\tilde{\mathcal T}
+\frac12(\hat x\cdot x')^2\,\partial^2_{\eta_{\rm ret}}\tilde{\mathcal T}\Bigg]+\mathcal O(x'^3),
\end{align}
where $\tilde{\mathcal T}$ and its derivatives on the right-hand side are evaluated at $(\eta_{\rm ret},\vec x')$,
with $\eta_{\rm ret}=\eta-r$, and $x\cdot y=x^ay^b\delta_{ab}$.

The zeroth-order term in~\eqref{expan} is isotropic and therefore contributes only to the
expansion of $\mathcal H$, not to its shear. The first-order terms read
\begin{equation}
\frac{4\eta\,\hat x_b}{r\eta_{\rm ret}}\,\partial_{\eta_{\rm ret}}\!\int d^3x'\,x'^b\,\tilde{\mathcal T}(\eta_{\rm ret},\vec x')
+\frac{4\eta\,\hat x_b\,(\eta_{\rm ret}-r)}{r^2\eta_{\rm ret}^2}\int d^3x'\,x'^b\,\tilde{\mathcal T}(\eta_{\rm ret},\vec x'),
\end{equation}
with $\eta_{\rm ret}=\eta-r$. They are therefore of the form $\hat x^b F_b(\eta,r)$, where $F_b$ does
not depend on the angles. They enter the shear only through
$(\mathring D_A\mathring D_B\xi^v)^{\rm TF}$, and hence only via $\mathring D_A\mathring D_B\hat x^b$.
By the Gauss formula for the unit sphere in $\mathbb R^3$ (with tangent vectors $e_A=\partial_A\hat x^a\partial_a$,
outward normal $n=\hat x^a\partial_a$, second fundamental form $\mathrm{II}(e_A,e_B)=-\mathring q_{AB}\,n$),
\begin{equation}\label{gauss}
\partial_A\partial_B\hat x^a=\mathring\Gamma^C_{AB}\,\partial_C\hat x^a-\mathring q_{AB}\,\hat x^a ,
\end{equation}
so that
\begin{equation}\label{DDx}
\mathring D_A\mathring D_B\hat x^a=\partial_A\partial_B\hat x^a-\mathring\Gamma^C_{AB}\,\partial_C\hat x^a=-\mathring q_{AB}\,\hat x^a .
\end{equation}
This is pure trace, so these terms do not contribute to $(\mathring D_A\mathring D_B\xi^v)^{\rm TF}$,
and the dipole terms can be omitted from the energy flux formula. Hence the first non-vanishing contribution of
$\tilde\chi$ to the shear is the anisotropic part of the second-order term, which we denote by
$(\tilde\chi)^{(2)}_{\rm aniso}$:
\begin{align}
(\tilde\chi)^{(2)}_{\rm aniso}(\eta,\vec x)
={}&\frac{4\eta}{r\eta_{\rm ret}}\int d^3 x'\,(\hat x\cdot x')^2\Big(\frac{1}{2r}\,\partial_{\eta_{\rm ret}}\tilde{\mathcal T}
+\frac12\,\partial^2_{\eta_{\rm ret}}\tilde{\mathcal T}\Big)\nonumber\\
&+4\eta\,\frac{\eta_{\rm ret}-r}{r^2\eta_{\rm ret}^2}\int d^3 x'\,(\hat x\cdot x')^2\,\partial_{\eta_{\rm ret}}\tilde{\mathcal T}\nonumber\\
&+2\eta\,\frac{3\eta_{\rm ret}^2-3r\eta_{\rm ret}+2r^2}{r^3\eta_{\rm ret}^3}\int d^3 x'\,(\hat x\cdot x')^2\,\tilde{\mathcal T},
\end{align}
with $\tilde{\mathcal T}$ evaluated at $(\eta_{\rm ret},\vec x')$. Here only the terms proportional to
$(\hat x\cdot  x')^2$ have been kept, since those proportional to $x'^2:=x'\cdot x'$ are isotropic; moreover, only
the trace-free part of the moment $\int d^3 x'\,x'_bx'_c\,\tilde{\mathcal T}$ contributes to the shear.

The quadrupolar moment of $\tilde{\mathcal T}$ can be expressed in terms of the mass and pressure
quadrupole moments. Using $T_{\eta\eta}=a^2\rho$, $\delta^{cd}T_{cd}=a^2\sum_kp_{(k)}$ and
$\int d^3 x\,\rho\,x_ax_b=a^{-5}Q^{(\rho)}_{ab}$ (and similarly for the pressure), we find
\begin{align}\label{tildeTquadrupole}
\int d^3 x'\,x'_ax'_b\,\tilde{\mathcal T}(\eta,\vec x')
&=\int d^3 x'\,x'_ax'_b\big(T_{\eta\eta}+\delta^{cd}T_{cd}\big)
=\frac{1}{H^2\eta^2}\int d^3 x'\,x'_ax'_b\Big(\rho+\sum_kp_{(k)}\Big)\nonumber\\
&
=-H^3\eta^3\big(Q^{(\rho)}_{ab}+Q^{(p)}_{ab}\big).
\end{align}
Inserting this, evaluated at $\eta_{\rm ret}$, into $(\tilde\chi)^{(2)}_{\rm aniso}$ and restricting to $\mathcal H$,
where $\eta_{\rm ret}=2\eta$ and $r=-\eta$, a straightforward calculation gives
\begin{align}
(\tilde\chi)^{(2)}_{\rm aniso}\hat=\hat x^b\hat x^c\Big(8H^3\eta^2\,\partial^2_{\eta_{\rm ret}}
-8H^3\eta\,\partial_{\eta_{\rm ret}}+4H^3\Big)\big(Q^{(\rho)}_{bc}+Q^{(p)}_{bc}\big),
\end{align}
with the moments evaluated at $\eta_{\rm ret}=2\eta$. Since the trace $\chi$ is
isotropic on $\mathcal H$, this is also the anisotropic part of $\hat\chi_{\eta\eta}=({\tilde\chi}-\chi)|_\mathcal{H}$, which
is the quantity entering $\gamma_{uu}$.

The expansion of $\chi_a$ follows from~\eqref{expan} by replacing $\tilde{\mathcal T}$ by $\mathcal T_a$. The
zeroth-order term does not contribute, since $\int d^3 x'\,\mathcal T_a$ is proportional to the
conserved total momentum of the source, which vanishes since we work in the rest frame of the source. In contrast to the case
of $\tilde\chi$, however, the first-order term,
\begin{align}
\frac{4\eta\,\hat x^b}{r\eta_{\rm ret}}\,\partial_{\eta_{\rm ret}}\int d^3 x'\,x'_b\,\mathcal T_a(\eta_{\rm ret},\vec x')
+\frac{4\eta\,\hat x^b(\eta_{\rm ret}-r)}{r^2\eta_{\rm ret}^2}\int d^3 x'\,x'_b\,\mathcal T_a(\eta_{\rm ret},\vec x'),
\end{align}
does not vanish, and its symmetric part can be expressed in terms of the quadrupole moments. Since
\begin{align}
 \partial^c\big(x'_ax'_b\,\mathcal T_c\big)=x'_b\,\mathcal T_a+x'_a\,\mathcal T_b+x'_ax'_b\, \partial^c\mathcal T_c ,
\end{align}
and the integral of the total divergence vanishes because $\mathcal T_c$ has compact support,
we obtain
\begin{align}
\int d^3 x'\,x'_{(b}\mathcal T_{a)}(\eta_{\rm ret},\vec x')
=-\frac12\int d^3 x'\,x'_ax'_b\,\partial^c\mathcal T_c(\eta_{\rm ret},\vec x').
\end{align}
The projection of the conservation equation $\bar\nabla^\mu T_{\mu\nu}=0$ along the time direction reads
(cf.\ \cite{ABK3}, Eq.~(3.11))
\begin{align}
\partial^c\mathcal T_c=e^{3Ht}\Big(\partial_t\rho+3H\rho+H\sum_kp_{(k)}\Big).
\end{align}
 Using $\int d^3 x\,\rho\,x_ax_b=e^{-5Ht}Q^{(\rho)}_{ab}$, and similarly for the
pressure, we obtain
\begin{align}
\int d^3 x'\,x'_{(b}\mathcal T_{a)}
&=-\frac12\,e^{3Ht}\int d^3 x'\,x'_ax'_b\Big(\partial_t\rho+3H\rho+H\sum_kp_{(k)}\Big)\nonumber\\
&=-\frac12\,e^{-2Ht}\Big(\partial_tQ^{(\rho)}_{ab}-2HQ^{(\rho)}_{ab}+HQ^{(p)}_{ab}\Big),
\end{align}
all quantities being evaluated at the retarded time $t_{\rm ret}$ corresponding to $\eta_{\rm ret}$.
Inserting this into the first-order term and restricting to $\mathcal H$, we find for the
contribution of the symmetric part of the dipole moment
\begin{align}
(\chi_a)^{(1)}_{\rm sym}\hat=-2H^3\,\hat x^b\Big(4\eta^2\,\partial^2_{\eta_{\rm ret}}Q^{(\rho)}_{ab}
+4\eta\,\partial_{\eta_{\rm ret}}Q^{(\rho)}_{ab}-2Q^{(\rho)}_{ab}-2\eta\,\partial_{\eta_{\rm ret}}Q^{(p)}_{ab}+Q^{(p)}_{ab}\Big),
\end{align}
with the moments evaluated at $\eta_{\rm ret}=2\eta$.

We now show that the antisymmetric part of the dipole term does not contribute to the shear. Its
contribution to $\chi_a$ is of the form $\hat x^bA_{ab}$, with $A_{ab}$ antisymmetric and, on $\mathcal H$, depending
only on $\eta$. In $\gamma_{uu}$, see~\eqref{gammaH}, $\chi_a$ enters only through $\hat x^a\chi_a$, which vanishes for
this part since $\hat x^a\hat x^bA_{ab}=0$. In $\gamma_{uA}$, it enters through $\partial_A\hat x^a\chi_a=\mathring D_A\hat x^a\,\chi_a$,
so that its contribution to the trace-free part of $\mathring D_{(A}\gamma_{B)u}$ is proportional to
\begin{align}
\mathring D_{(A}\Big[\big(\mathring D_{B)}\hat x^a\big)\hat x^bA_{ab}\Big]
=\big(\mathring D_{(A}\mathring D_{B)}\hat x^a\big)\hat x^bA_{ab}+\mathring D_{(A}\hat x^a\,\mathring D_{B)}\hat x^b\,A_{ab}.
\end{align}
The first term vanishes by~\eqref{DDx}, since $-\mathring q_{AB}\,\hat x^a\hat x^bA_{ab}=0$,
and the second because $\mathring D_{(A}\hat x^a\,\mathring D_{B)}\hat x^b$ is symmetric in
$a,b$ while $A_{ab}$ is antisymmetric. Therefore, only the symmetric part of the dipole term
contributes to the shear.

\subsection{The complete horizon formula}\label{horizonformula}

With the explicit expressions of $(\tilde\chi)^{(2)}_{\rm aniso}$ and $(\chi_a)^{(1)}_{\rm sym}$ in terms of the
quadrupole moments, we can now evaluate the two trace-free combinations~\eqref{tf}
and~\eqref{tt-ff}. Each of them receives three contributions: a direct one from the angular
components $\gamma_{AB}$, which involves only $\chi_{ab}$, and two contributions from the gauge vector,
one from $\xi^v$, i.e.\ from the integral of $\gamma_{uu}$, and one from $\xi^A$, i.e.\ from $\gamma_{uA}$. The
latter two contain $\chi_a$ and $\chi_{\eta\eta}$ and are absent from the formulas of ABK and HV. Since
only trace-free combinations are needed, all isotropic parts of the perturbation drop out.
Starting with the $\theta\varphi$-component, we find 
\begin{align}
   T^\mu\partial_\mu\tilde \gamma_{\theta\varphi}
    \hat=&  -\frac{\eta} {H}\partial_\varphi\hat x^a\partial_\theta \hat x^b \frac{d}{d\eta}\hat\chi_{ ab}+ \frac{4H}{\eta}\mathring D_\theta \mathring D_\varphi\int_\eta^0 d\eta' ~ {\eta'}^{2} \gamma_{uu} \nonumber\\
    &+2H\eta\Big( \mathring D_\varphi \gamma_{u\theta}+\mathring D_\theta\gamma_{u\varphi} \Big)\nonumber\\
    \hat=& -8H^2{\eta} \partial_\varphi\hat x^a\partial_\theta \hat x^b \bigg(2\eta^2\partial^3_{\eta_\text{ret} }Q_{ab}^{(\rho)}+4\eta\partial^2_{\eta_\text{ret}} Q_{ab}^{(\rho)}-\eta\partial^2_{\eta_\text{ret}} Q_{ab}^{(p)}\bigg)\nonumber\\
    &+ \tfrac{4H^2}{\eta}\partial_\varphi\hat x^a\partial_\theta \hat x^b\int^0_\eta d\eta' ~  \bigg( 16\eta'^2\partial^2_{\eta_\text{ret}} Q^{(\rho)}_{ab}+8\eta' \partial_{\eta_\text{ret}} Q^{(\rho)}_{ab}-4 Q^{(\rho)}_{ab}+2Q_{ab}^{(\rho)}(-\infty)\nonumber\\
&+4\eta'^2\partial^2_{\eta_\text{ret}}Q^{(p)}_{ab}-
10 \eta' \partial_{\eta_\text{ret}}Q^{(p)}_{ab}+5Q^{(p)}_{ab}-Q_{ab}^{(p)}(-\infty)\bigg) \nonumber\\
    &+4H^2 \partial_\theta \hat x^b \partial_\varphi \hat x^a \Big( 8\eta^2\partial^2_{\eta_\text{ret}} Q^{(\rho)}_{ab}+8\eta \partial_{\eta_\text{ret}} Q^{(\rho)}_{ab}-4 Q^{(\rho)}_{ab}+2 Q_{ab}^{(\rho)}(-\infty)\nonumber\\
    &-4\eta \partial_{\eta_\text{ret}}Q^{(p)}_{ab}+2 Q^{(p)}_{ab}- Q_{ab}^{(p)}(-\infty)\Big)\nonumber\\
    \hat=& 4H^2\partial_\theta \hat x^b \partial_\varphi \hat x^a \Bigg(-4\eta^3\partial^3_{\eta_\text{ret}} Q_{ab}^{(\rho)}+2\eta^2\partial^2_{\eta_\text{ret}} Q_{ab}^{(p)}-6\eta\partial_{\eta_\text{ret}}Q^{(p)}_{ab}+9Q^{(p)}_{ab}+\frac{12}{\eta}\int^0_\eta d\eta' ~  Q^{(p)}_{ab}\Bigg),
\end{align}
where the integral over $\eta'$ was simplified by two integrations by parts, and the moments are
evaluated at $\eta_{\rm ret}=2\eta$ outside the integrals and at $\eta'_{\rm ret}=2\eta'$ inside them. Similarly, we compute the other term~\eqref{tt-ff} present in the energy flux formula
\begin{align}
   T^\mu\partial_\mu \tilde \gamma_{\theta\theta} -\frac{1}{\sin^2\theta} T^\mu\partial_\mu \tilde \gamma_{\varphi\varphi} 
\hat=&-\frac{\eta}{H}\partial_\theta \hat x^a\partial_\theta \hat x^b \frac{d}{d\eta}\hat\chi_{ab}
+ \frac{\eta}{\sin^2\theta}\frac{1}{H}\partial_\varphi \hat x^a\partial_\varphi \hat x^b\frac{d}{d\eta}\hat\chi_{ab} \nonumber\\
&+\frac{4H}{\eta}(\partial^2_\theta -\cot\theta\partial_\theta- \frac{1}{\sin^2\theta}\partial_\varphi^2 )\int^0_\eta d\eta' ~ {\eta '}^{2} \gamma_{uu} +{8H\eta}\left(\mathring D_{(A} \gamma_{B)u} \right)^\text{TF}_{\theta\theta}\nonumber\\
\hat=& 4H^2\left(\partial_\theta \hat x^a\partial_\theta \hat x^b-\frac{1}{\sin^2\theta}\partial_\varphi \hat x^a\partial_\varphi \hat x^b\right) \Bigg(-4\eta^3\partial^3_{\eta_\text{ret}} Q_{ab}^{(\rho)}\nonumber\\
&+2\eta^2\partial^2_{\eta_\text{ret}} Q_{ab}^{(p)}-6\eta\partial_{\eta_\text{ret}}Q^{(p)}_{ab}+9Q^{(p)}_{ab}+\frac{12}{\eta}\int^0_\eta d\eta' ~  Q^{(p)}_{ab}\Bigg),
\end{align}
where, as for the $\theta\varphi$ component, the integral over $\eta'$ was simplified by integrations by
parts and the moments are evaluated at $\eta_{\rm ret}=2\eta$ and $\eta'_{\rm ret}=2\eta'$, respectively. We also used
\begin{align}
  {8H\eta}\left(\mathring D_{(A} \gamma_{B)u} \right)^\text{TF}_{\theta\theta}&=  {4H\eta}\left(\mathring D_\theta \gamma_{u\theta} -\frac{1}{\sin^2\theta}\mathring D_\varphi \gamma_{u\varphi}  \right)\nonumber\\
   &=  {4} H^2\left(\partial_\theta \hat x^a \partial_\theta \hat x^b - \frac{1}{\sin^2\theta}\partial_\varphi \hat x^a \partial_\varphi \hat x^b  \right)\Big(  8\eta^2\partial^2_{\eta_\text{ret}} Q^{(\rho)}_{ab}\nonumber\\
   &+8\eta \partial_{\eta_\text{ret}} Q^{(\rho)}_{ab}-4 Q^{(\rho)}_{ab}+2 Q_{ab}^{(\rho)}(-\infty)-4\eta \partial_{\eta_\text{ret}}Q^{(p)}_{ab}+2 Q^{(p)}_{ab}- Q_{ab}^{(p)}(-\infty)\Big),
\end{align}
and 
\begin{align}
(\partial^2_\theta -\cot\theta\partial_\theta- \frac{1}{\sin^2\theta}\partial_\varphi^2)\hat x^a\hat x^b&=(\mathring D_\theta\mathring D_\theta-\frac{1}{\sin^2\theta}\mathring D_\varphi\mathring D_\varphi)\hat x^a\hat x^b=2(\partial_\theta \hat x^a \partial_\theta \hat x^b - \frac{1}{\sin^2\theta}\partial_\varphi \hat x^a \partial_\varphi \hat x^b).
\end{align}
By introducing
\begin{align}
\mathcal C_{ab}&:=2H^3\Big(-4\eta^3\partial^3_{\eta_{\rm ret}}Q^{(\rho)}_{ab}+2\eta^2\partial^2_{\eta_{\rm ret}}Q^{(p)}_{ab}
-6\eta\,\partial_{\eta_{\rm ret}}Q^{(p)}_{ab}+9Q^{(p)}_{ab}+\frac{12}{\eta}\int_\eta^0d\eta'\,Q^{(p)}_{ab}(2\eta')\Big),\nonumber\\
 C_{AB}&:=\partial_A\hat x^a\partial_B\hat x^b\,\mathcal C_{ab},
\end{align}
the results take the compact form
\begin{align}
T^\mu\partial_\mu\tilde\gamma_{\theta\varphi}\hat=\frac2H\, C_{\theta\varphi},\qquad
T^\mu\partial_\mu\tilde\gamma_{\theta\theta}-\frac{1}{\sin^2\theta}T^\mu\partial_\mu\tilde\gamma_{\varphi\varphi}\hat=\frac4H\, C^{\rm TF}_{\theta\theta},
\end{align}
with $ C^{\rm TF}_{\theta\theta}=\frac12\big( C_{\theta\theta}-\sin^{-2}\theta\, C_{\varphi\varphi}\big)$. The pressure terms in $\mathcal{C}_{ab}$ are retained
here for completeness; they lie beyond the accuracy of
the approximation, which we discuss in the next section. Their incompleteness is visible already here: for a stationary source the
pressure part of $\mathcal C_{ab}$ tends to $-6H^3Q^{(p)}_{ab}$ rather than
to zero. The shear is simply $\sigma_{AB}\hat=\frac1H\, C^{\rm TF}_{AB}$:
\begin{align}
\sigma_{\theta\theta}=\tfrac14\Big(T^\mu\partial_\mu\tilde\gamma_{\theta\theta}-\frac{1}{\sin^2\theta}T^\mu\partial_\mu\tilde\gamma_{\varphi\varphi}\Big)
=\frac1H\, C^{\rm TF}_{\theta\theta}=-\frac{\sigma_{\varphi\varphi}}{\sin^2\theta},\qquad
\sigma_{\theta\varphi}=\tfrac12T^\mu\partial_\mu\tilde\gamma_{\theta\varphi}=\frac1H\, C_{\theta\varphi}.
\end{align}

Consequently,
\begin{align}\label{energy1}
E_T^\text{DRLS}&=\frac{1}{8\pi}\int_{\mathcal H}d^3V\,\Big(\sigma_{AB}\sigma^{AB}-\tfrac12\Theta^2\Big)\nonumber\\
&=\frac{H^2}{4\pi}\int_{\mathcal H}dtd\Omega \,\left(\sigma_{\theta\theta}^2+\frac{\sigma_{\theta\varphi}^2}{\sin^2\theta}\right)\nonumber\\
&=\frac{1}{4\pi}\int_{\mathcal H}dtd\Omega \,\left({{C}_{\theta\theta}^\text{TF}}^2+\frac{{{C}^\text{TF}_{\theta\varphi}}^2}{\sin^2\theta}\right)\nonumber\\
&=\frac{1}{8\pi}\int_{\mathcal H}dtd\Omega \,\left(P^{ac}P^{bd}-\tfrac{1}{2}P^{ab}P^{cd}\right)\mathcal C_{ab}\mathcal C_{cd},
\end{align}
where $d\Omega$ is the area element of a unit sphere, and $P^{ab}=\delta^{ab}-\hat x^a\hat x^b$ is the projector onto the plane orthogonal to $\hat x$. Since $\mathcal C_{ab}$ is symmetric,
\begin{align}
\Big(P^{ac}P^{bd}-\tfrac12P^{ab}P^{cd}\Big)\mathcal C_{ab}\mathcal C_{cd}=\Lambda^{abcd}(\hat x)\,\mathcal C_{ab}\mathcal C_{cd},
\end{align}
where, for a unit vector $\hat n$, the algebraic projector is defined as
\begin{align}\label{eq:TTproj}
\Lambda^{abcd}(\hat n):=\tfrac12\big(P^{ac}P^{bd}+P^{ad}P^{bc}\big)-\tfrac12P^{ab}P^{cd},
\qquad P^{ab}(\hat n):=\delta^{ab}-\hat n^a\hat n^b ,
\end{align}
so that the projector above is $P^{ab}=P^{ab}(\hat x)$. On $\mathcal H$ the Cartesian components $\mathcal C_{ab}$ depend
only on $t$, so the only angle-dependent factor is $\Lambda(\hat x)$. Its angular integral, computed in
Appendix~\ref{apB} for an arbitrary unit vector, is
\begin{align}\label{eq:Lambdaavg}
\oint d\Omega\,\Lambda_{ab}{}^{cd}(\hat n)=\frac{8\pi}{5}\Big(\delta^c_{(a}\delta^d_{b)}-\tfrac13\delta_{ab}\delta^{cd}\Big),
\end{align}
so that
\begin{align}\label{DRLS}
E^{\rm DRLS}_T=\frac{1}{8\pi}\int_{\mathcal H}dt\,d\Omega\,\Lambda^{abcd}(\hat x)\,\mathcal C_{ab}\mathcal C_{cd}
=\frac15\int_{-\infty}^{\infty}dt\,\mathcal C^{\rm STF}_{ab}\mathcal C^{\rm STF}_{cd}\,\delta^{ac}\delta^{bd},
\end{align}
where
\begin{align}\label{STF}
\mathcal C^{\rm STF}_{ab}:=\Big(\delta^c_{(a}\delta^d_{b)}-\tfrac13\delta_{ab}\delta^{cd}\Big)\mathcal C_{cd}
\end{align}
is the symmetric trace-free (STF) part of $\mathcal C_{ab}$. In terms of the retarded time, the mass-quadrupole part of $\mathcal C_{ab}$ takes the simple form
\begin{align}
    \mathcal C^{(\rho)}_{ab}=-8H^3\eta^3\partial^3_{\eta_\text{ret}} Q_{ab}^{(\rho)}=\partial_t^3Q_{ab}^{(\rho)}+3H\partial_t^2Q_{ab}^{(\rho)}+2H^2\partial_tQ_{ab}^{(\rho)}=\partial_t(\partial_t+H)(\partial_t+2H)\,Q^{(\rho)}_{ab}.
\end{align}
The final result is remarkably simple. In the mass-quadrupole sector, the horizon field $\mathcal C^{(\rho)}_{ab}$ is a local
expression in the time derivatives of the mass quadrupole, with no integral over the history of
the source, even though the individual contributions involve such integrals through the gauge
vector. In the limit $H\to0$ it reduces to $\partial_t^3Q^{(\rho)}_{ab}$, and Eq.~\eqref{DRLS} reduces to Einstein's
quadrupole formula.

  \section{Comparison of the quadrupole formulas}\label{sec:comparison}

In this section we compare the mass-quadrupole sector of the complete horizon formula~\eqref{DRLS} with the quadrupole formulas
of ABK~\cite{ABK3}, evaluated at $\mathcal I^+$, and of HV~\cite{HV}, evaluated on $\mathcal H$.
All three radiation fields are expressed in terms of the same mass quadrupole moments, as functions of
the retarded time $t$, and with $\mathcal L_T=\partial_t-2H$ (see~\eqref{LTpartial}). 

\subsection{The ABK formula}\label{sec:ABK}

The energy flux through $\mathcal I^+$ obtained by ABK reads~\cite{ABK3}
\begin{align}\label{eq:ABK-flux}
E^{\rm ABK}_T=\frac{1}{8\pi}\int_{\mathcal I^+}dT\,d^2S\;
\mathcal R_{ab}(\vec x)\,\mathcal R^{\rm TT}_{cd}(\vec x)\,\mathring q^{ac}\mathring q^{bd},
\end{align}
where $d^2S$ is the area element of the unit sphere, $T$ is the Killing parameter along
$\mathcal I^+$ and the radiation field is
\begin{align}\label{eq:ABK-R}
\mathcal R_{ab}=\Big[\dddot Q^{(\rho)}_{ab}+3H\ddot Q^{(\rho)}_{ab}+2H^2\dot Q^{(\rho)}_{ab}
+H\ddot Q^{(p)}_{ab}+3H^2\dot Q^{(p)}_{ab}+2H^3Q^{(p)}_{ab}\Big](\eta_{\rm ret}),
\end{align}
with dots denoting Lie derivatives along $T^\alpha$. Using~\eqref{LTpartial}, this becomes
\begin{align}\label{eq:ABK-R-expanded}
\mathcal R_{ab}&=\partial_t(\partial_t-H)(\partial_t-2H)\,Q^{(\rho)}_{ab}+H\,\partial_t(\partial_t-H)\,Q^{(p)}_{ab}.
\end{align}
On $\mathcal I^+$ we have $\eta=0$ and $\eta_{\rm ret}=-r$, so that $r=e^{-Ht}/H$ and $dT=dr/(rH)$. In particular, the Cartesian components of
$\mathcal R_{ab}$ depend only on $r$ and, due to our assumptions on the system, $\mathcal R_{ab}$ is of compact support.

The superscript TT in~\eqref{eq:ABK-flux} denotes the transverse-traceless part of the
decomposition~\cite{ABK3, AB}
\begin{align}\label{eq:decomp}
\mathcal R_{ab}=\tfrac13\,\delta_{ab}\,\delta^{cd}\mathcal R_{cd}
+\Big(\partial_a\partial_b-\tfrac13\,\delta_{ab}\,\partial^2\Big)B
+2\,\partial_{(a}B^T_{b)}+\mathcal R^{\rm TT}_{ab},
\qquad
\partial^aB^T_a=\partial^a\mathcal R^{\rm TT}_{ab}=\delta^{ab}\mathcal R^{\rm TT}_{ab}=0.
\end{align}
This decomposition becomes algebraic in momentum space, and it is
therefore convenient to consider the Fourier transform\footnote{In this subsection a hat denotes the
Fourier transform of a quantity on the slice $\eta=0$, rather than its restriction to the horizon. This
should cause no confusion, since no quantities on the horizon appear here.}
\begin{align}
\hat{\mathcal R}_{ab}(\vec k)=\int d^3x\,e^{-i\vec k\cdot\vec x}\,\mathcal R_{ab}(\vec x).
\end{align}
For a source that is stationary outside a finite time interval, $\mathcal R_{ab}$ vanishes outside a bounded
shell on $\mathcal I^+$, on which it is bounded; hence $\mathcal R_{ab}\in L^1(\mathbb R^3)\cap L^2(\mathbb R^3)$, and its Fourier
transform is a bounded, continuous and square-integrable function, with no distributional part at
$\vec k=0$. Inserting the Fourier representations of $\mathcal R$, $B$, $B^T_a$ and $\mathcal R^{\rm TT}_{ab}$
into~\eqref{eq:decomp}, using $\partial_ae^{i\vec k\cdot\vec x}=ik_a\,e^{i\vec k\cdot\vec x}$, and the uniqueness of the Fourier
transform, we find
\begin{align}\label{eq:decompk}
\hat{\mathcal R}_{ab}(\vec k)=\tfrac13\delta_{ab}\,\delta^{cd}\hat{\mathcal R}_{cd}-\Big(k_ak_b-\tfrac13\delta_{ab}\,k^2\Big)\hat B
+2i\,k_{(a}\hat B^T_{b)}+\hat{\mathcal R}^{\rm TT}_{ab},
\end{align}
with $k^a\hat B^T_a=k^a\hat{\mathcal R}^{\rm TT}_{ab}=\delta^{ab}\hat{\mathcal R}^{\rm TT}_{ab}=0$.

The TT part can therefore be extracted algebraically, as is standard in the cosmological
gravitational-wave literature~\cite{TTcosmo1, TTcosmo2, TTcosmo3}. Let $\Lambda_{ab}{}^{cd}(\hat k)$ be the
projector~\eqref{eq:TTproj} evaluated at $\hat n=\hat k$. Since
\begin{align}
\Lambda_{ab}{}^{cd}\,\delta_{cd}=0,\qquad \Lambda_{ab}{}^{cd}\,\hat k_c\hat k_d=0,\qquad
\Lambda_{ab}{}^{cd}\,\hat k_{(c}\hat B^T_{d)}=0,
\end{align}
while $\Lambda_{ab}{}^{cd}\hat{\mathcal R}^{\rm TT}_{cd}=\hat{\mathcal R}^{\rm TT}_{ab}$ because $P_a{}^c\hat{\mathcal R}^{\rm TT}_{cd}=\hat{\mathcal R}^{\rm TT}_{ad}$ and
$P^{cd}\hat{\mathcal R}^{\rm TT}_{cd}=0$, applying $\Lambda(\hat k)$ to~\eqref{eq:decompk} gives
\begin{align}
\hat{\mathcal R}^{\rm TT}_{ab}(\vec k)=\Lambda_{ab}{}^{cd}(\hat k)\,\hat{\mathcal R}_{cd}(\vec k).
\end{align}
At each $\vec k\neq0$, the four terms in~\eqref{eq:decompk} are the images of the symmetric tensor $\hat{\mathcal R}_{ab}$ under mutually
orthogonal projectors. Hence the longitudinal parts $(k_ak_b-\frac13\delta_{ab}k^2)\hat B$ and $k_{(a}\hat B^T_{b)}$, as well as
$\hat{\mathcal R}^{\rm TT}_{ab}$, are bounded by $|\hat{\mathcal R}|$, where $|\hat{\mathcal R}|^2:=\delta^{ac}\delta^{bd}\,\hat{\mathcal R}_{ab}\,\overline{\hat{\mathcal R}}_{cd}$, and are therefore
square integrable, although $\hat B$ itself is singular as $k^{-2}$ at the origin. The fact that $\Lambda(\hat k)$
is undefined at the single point $\vec k=0$ is irrelevant for square-integrable functions.

This shows that to extract the TT part of symmetric  $\mathcal{R}_{ab}$, we can first transform it to the Fourier space, take its projection using $\Lambda$ and then transform it back to the position space, namely
\begin{align}
    \mathcal R^\text{\rm TT}_{ab}(\vec x)&=\frac{1}{(2\pi)^3}\int dk \ k^2 \oint d\Omega_k\,e^{i\vec k\cdot\vec x}{\Lambda_{ab}}^{cd} \hat{\mathcal R}_{cd}(k).
\end{align}
The ABK formula contains integration over the angles, which is convenient to perform next
\begin{align}
    \oint d\Omega_x \mathcal R^\text{\rm TT}_{ab}(\vec x)&=\frac{1}{(2\pi)^3}\int dk \ k^2 \oint d\Omega_k\oint d\Omega_x e^{i\vec k\cdot\vec x} {\Lambda_{ab}}^{cd} \hat{\mathcal R}_{cd}(k)\nonumber\\
    &=\frac{1}{2\pi^2}\int dk\oint d\Omega_k \ k \frac{\sin kr}{r} {\Lambda_{ab}}^{cd} \hat{\mathcal R}_{cd}(k).
\end{align}
Therefore, analogously to \eqref{eq:Lambdaavg}, we obtain
\begin{align}
    \oint d\Omega_x \mathcal R^\text{\rm TT}_{ab}(\vec x)&=\frac{4}{5\pi}\int dk \ k \frac{\sin kr}{r}  \hat{\mathcal R}^{\text{STF}}_{ab}(k).
\end{align}
The result is just the inverse Fourier transform of a radial function
\begin{align}
    \oint d\Omega_x \mathcal R^\text{\rm TT}_{ab}(\vec x)=\frac{4}{5\pi}\int dk \ k \frac{\sin kr}{r}  \hat{\mathcal R}^{\text{STF}}_{ab}(k)=\frac{8\pi}{5}{\mathcal R}^{\text{STF}}_{ab}.
\end{align}
Consequently, since the Cartesian components of $\mathcal R_{ab}$ depend only on $r$, and since
$\mathring q^{ab}=\delta^{ab}$ in Cartesian coordinates,
\begin{align}
\oint d\Omega_x\,\mathcal R_{ab}\,\mathcal R^{\rm TT}_{cd}(\vec x)\,\mathring q^{ac}\mathring q^{bd}
=\frac{8\pi}{5}\,\mathcal R_{ab}\,\mathcal R^{\rm STF}_{cd}\,\delta^{ac}\delta^{bd}
=\frac{8\pi}{5}\,\mathcal R^{\rm STF}_{ab}\,\mathcal R^{\rm STF}_{cd}\,\delta^{ac}\delta^{bd},
\end{align}
where in the last step we used that the trace part of $\mathcal R_{ab}$ drops out in the contraction
with the trace-free $\mathcal R^{\rm STF}_{cd}$.
With $dT=dt$ along $\mathcal I^+$, the total energy flux of ABK is therefore
\begin{align}\label{eq:EABK}
E^{\rm ABK}_T=\frac15\int_{-\infty}^{\infty}dt\,\mathcal R^{\rm STF}_{ab}\mathcal R^{\rm STF}_{cd}\,\delta^{ac}\delta^{bd}.
\end{align}
It has exactly the same form as the horizon formula~\eqref{DRLS}, with the radiation field
$\mathcal R_{ab}$ at $\mathcal I^+$ in place of the horizon field $\mathcal C_{ab}$. Although the TT projection used by ABK is non-local, at quadrupole order its effect on the total energy
reduces to taking the STF part, exactly as for the local tt projection on the horizon, as we show in
Sec.~\ref{sec:HV}.

\subsection{The HV formula}\label{sec:HV}

On the cosmological horizon, after discarding a total-derivative term, HV obtain~\cite{HV}
\begin{align}\label{eq:HV}
E^{\rm HV}_T=\frac{1}{8\pi}\int_{\mathcal H}dT\,d^2S\;
\mathcal R^{\rm tt}_{ab}\,\mathcal R^{\rm tt}_{cd}\,\mathring q^{ac}\mathring q^{bd},
\quad \text{with} \quad
\mathcal R^{\rm tt}_{ab}=\Lambda_{ab}{}^{cd}(\hat x)\,\mathcal R_{cd},
\end{align}
where $\Lambda_{ab}{}^{cd}(\hat x)$ is the projector~\eqref{eq:TTproj} but here with $\hat n$ replaced by
the radial direction $\hat x$, and $\mathcal R_{ab}$ is the same radiation field as
in~\eqref{eq:ABK-R}. Since $\Lambda(\hat x)$ is a symmetric projector, the following holds
\begin{align}
    \mathcal {R}^{\rm tt}_{ab}\mathcal R^{\rm tt}_{cd}\,\delta^{ac}\delta^{bd}=\mathcal R^{ab}\Lambda_{ab}{}^{cd}(\hat x)\mathcal R_{cd}.
\end{align}
On each cross-section of $\mathcal H$ the components $\mathcal R_{ab}$ depend only on $t$, so they
can be taken out of the angular integral. Computing the integral analogous to~\eqref{eq:Lambdaavg} results in
\begin{align}\label{eq:EHV}
E^{\rm HV}_T=\frac15\int_{-\infty}^{\infty}dt\;{\mathcal R}^{\rm STF}_{ab}\,\mathcal R^{\rm STF}_{cd}\,\delta^{ac}\delta^{bd}=E^{\rm ABK}_T .
\end{align}

 The TT and tt notions are genuinely different: pointwise, $\mathcal R^{\rm TT}_{ab}$ and
$\mathcal R^{\rm tt}_{ab}$ have different angular profiles, and the former is non-local in $r$, i.e.\
in retarded time~\cite{AB, BH}. As a consequence the flux per unit solid angle differs. However, the
total flux involves only the sphere average of the projected field contracted with a tensor that
is constant on the sphere and both projections yield
the same average, $\tfrac25\,\mathcal R^{\rm STF}_{ab}$. This explains the agreement between the TT and tt
results observed for binary systems~\cite{BH, HA}, and shows that it holds for any source at
quadrupole order.

\subsection{Comparison with the  DRLS formula}\label{sec:allpass}
We have just shown that the ABK and HV formulas yield the same total radiated energy, even when
the pressure contributions to the leading-order solution~\eqref{solutionRet} are included. The
reason is that both formulas involve only the spatial part $\chi_{ab}$ of the perturbation, which
depends on the source only through $\int d^3 x\,\mathcal T_{ab}$; by the conservation equation, this is a
single combination of the mass and pressure quadrupole moments, so that both enter the two
formulas in the same way. On the horizon, the shear also receives contributions from $\tilde\chi$ and
$\chi_a$, through the gauge vector, and these involve different combinations of the moments.

The pressure contributions are, however, suppressed by $\text{v}^2$ relative to the mass terms, and thus lie beyond the $\mathcal O(\text{v})$ accuracy of the
approximation. They are of the same order as the second moments $\int d^3 x\,x_cx_d\,\mathcal T_{ab}$ of the
spatial components of the stress-energy tensor. Only the trace of these moments,
$\delta^{ab}\int d^3 x\,x_cx_d\,\mathcal T_{ab}\propto Q^{(p)}_{cd}$, enters~\eqref{solutionRet}, through the time component of the
conservation equation. The remaining parts are neglected, although they contribute at the same
order: for isotropic stresses they give further terms proportional to $Q^{(p)}_{ab}$, and for
anisotropic stresses new stress moments as well. Moreover, at this order there is an
$H$-independent contribution, proportional to $\partial_t^3Q^{(p)}_{ab}$, known from the post-Newtonian theory
of gravitational radiation in Minkowski spacetime~\cite{BD}, which is absent from all three
formulas. The pressure terms in~\eqref{solutionRet}, and hence in all three formulas, therefore do
not capture the complete dependence on the pressure quadrupole at that order.

A complete comparison including pressure would require going beyond the leading order in the
expansions of $\chi_{ab}$, $\chi_a$ and $\tilde\chi$ simultaneously, since the corresponding higher moments are
related to each other by the gauge conditions; this lies beyond the scope of the present work. We
therefore restrict the comparison to the mass sector, which is complete at leading order in the
velocity of the source and to all orders in $H$, and show that all three formulas yield the same
total radiated energy.

Comparing $\mathcal C^{(\rho)}_{ab}$ from the DRLS formula~\eqref{DRLS} with $\mathcal R^{(\rho)}_{ab}$ from the ABK
formula~\eqref{eq:ABK-flux} yields
\begin{align}
\mathcal C^{(\rho)}_{ab}-\mathcal R^{(\rho)}_{ab}
&=\partial_t(\partial_t+H)(\partial_t+2H)\,Q^{(\rho)}_{ab}-\partial_t(\partial_t-H)(\partial_t-2H)\,Q^{(\rho)}_{ab}
=6H\,\partial_t^2Q^{(\rho)}_{ab},\\
\mathcal C^{(\rho)}_{ab}+\mathcal R^{(\rho)}_{ab}
&=2\,\partial_t^3Q^{(\rho)}_{ab}+4H^2\,\partial_tQ^{(\rho)}_{ab}.
\end{align}
With $W_{ab}:=\partial_tQ^{(\rho)\,\rm STF}_{ab}$ and a prime denoting $\partial_t$, the difference of the squares of the
STF parts is therefore a total time derivative,
\begin{align}\label{eq:RCdiff}
\left(\mathcal C^{(\rho)\,\rm STF}_{ab}\mathcal C^{(\rho)\,{\rm STF}}_{cd}-\mathcal R^{(\rho)\,\rm STF}_{ab}\mathcal R_{cd}^{(\rho)\,{\rm STF}}\right)\delta^{ac}\delta^{bd}
&=\big(\mathcal C-\mathcal R\big)^{\rm STF}_{ab}\big(\mathcal C+\mathcal R\big)_{cd}^{{\rm STF}}\delta^{ac}\delta^{bd}\nonumber\\
&=12H\,W'_{ab}\big(W''_{cd}+2H^2W_{cd}\big)\delta^{ac}\delta^{bd}\nonumber\\
&=6H\,\frac{d}{dt}\Big(W'_{ab}W'_{cd}+2H^2W_{ab}W_{cd}\Big)\delta^{ac}\delta^{bd},
\end{align}
which integrates to zero over the whole time, since for a source that is stationary outside a
finite time interval the moments are constant at early and late times, so that $W_{ab}=W'_{ab}=0$
there. Hence the total radiated energies for the mass sector coincide, $E^\text{DRLS}_T=E^\text{ABK}_T$.

\section{Power radiated by sources in de Sitter spacetime}\label{sec:power}

\subsection{Instantaneous powers}\label{sec:powers}

The power radiated through $\mathcal H$ at retarded time $t$ follows
from~\eqref{DRLS},
\begin{align}\label{eq:PDRS}
P^{\rm DRLS}(t)=\frac{1}{8\pi}\oint d\Omega\; C^{\rm TF}_{AB}\, C_{CD}^{{\rm TF}}\,\mathring q^{AC}\mathring q^{BD}
=\frac15\,\mathcal C^{\rm STF}_{ab}\mathcal C_{cd}^{{\rm STF}}\delta^{ac}\delta^{bd}.
\end{align}
The ABK power, with which the final HV
expression coincides, is $P^{\rm ABK}(t)=\frac15\,\mathcal R^{\rm STF}_{ab}\mathcal R^{{\rm STF}}_{cd}\delta^{ac}\delta^{bd}$. For the mass quadrupole,
by~\eqref{eq:RCdiff} and with $W_{ab}=\partial_tQ^{(\rho)\,\rm STF}_{ab}$,
\begin{align}\label{eq:Pdiff}
P^{\rm DRLS}-P^{\rm ABK}=\frac{dS}{dt},\qquad
S(t):=\frac{6H}{5}\Big(W'_{ab}W'_{cd}+2H^2\,W_{ab}W_{cd}\Big)\delta^{ac}\delta^{bd}\ \ge0 .
\end{align}
Since $S$ vanishes before and after the source is active, the total radiated energies coincide,
while at any intermediate retarded time $t$ the energy that has crossed the horizon exceeds the
energy that has reached $\mathcal I^+$ by $S(t)\ge0$. Since
total derivatives can be added to local flux densities, the precise amount,
and in general even the sign, of such a difference depends on the choice of
flux density; the one used here, $\sigma_{AB}\sigma^{AB}$, is geometrically
distinguished: through the Raychaudhuri equation, it determines the
second-order change of the area of the horizon cross-sections.

\subsection{Circular binary}\label{sec:binary}

We now consider the model of a binary system in de Sitter spacetime studied by Bonga and
Hazboun~\cite{BH}, and rederive their result using the ABK power formula written in terms of $\mathcal{R}^\text{STF}_{ab}$, in a few lines and without solving the Poisson equations needed to extract the TT part of $\mathcal{R}_{ab}$. The pressure quadrupole moment is neglected, and the mass quadrupole moment reads
\begin{align}\label{eq:QBH}
Q^{(\rho)}_{ab}(t)=\frac{\mu R_*^2}{2}\Big[&(1-\cos 2\Omega t)\,\nabla_a x\,\nabla_b x
+(1+\cos 2\Omega t)\,\nabla_a y\,\nabla_b y
-2\sin 2\Omega t\,\nabla_{(a}x\,\nabla_{b)}y\Big]\nonumber\\
&\times\left[1+\mathcal O\big(\sqrt{\Lambda}\,t_c\big)+\mathcal O\Big(\frac{m}{R_*}\Big)
+\mathcal O\Big(\frac{\mu}{R_*}\Big)\right],
\end{align}
where $\mu$ is the reduced mass, $m$ the total mass, $R_*$ the physical separation, $\Omega$ the orbital angular
frequency with respect to $t$, and $t_c$ the characteristic time scale of the orbit. We assume a circular orbit with fixed physical
separation and constant angular frequency, \begin{align}
    dR_*/dt=0 \quad \text{and} \quad d\Omega/dt=0,
\end{align} 
i.e.\ we neglect radiation reaction. In the basis
$\{\nabla_a x,\nabla_a y,\nabla_a z\}$,
\begin{align}
Q^{(\rho)}
=\frac{\mu R_*^2}{2}
\begin{pmatrix}
1-\cos 2\Omega t & -\sin 2\Omega t & 0\\
-\sin 2\Omega t & 1+\cos 2\Omega t & 0\\
0 & 0 & 0
\end{pmatrix}
=\frac{\mu R_*^2}{2}
\begin{pmatrix}
1 & 0 & 0\\
0 & 1 & 0\\
0 & 0 & 0
\end{pmatrix}
+{\rm Re}\big[\mathcal A\,e^{2i\Omega t}\big],
\end{align}
 where 
\begin{align}
\mathcal A=\frac{\mu R_*^2}{2}
\begin{pmatrix}
-1 & i & 0\\
i & 1 & 0\\
0 & 0 & 0
\end{pmatrix},\qquad
\mathcal A_{ab}\mathcal A_{cd}\delta^{ac}\delta^{bd}=0,\qquad \mathcal A_{ab}\bar{\mathcal A}_{cd}\delta^{ac}\delta^{bd}=\mu^2R_*^4 .
\end{align}
The matrix $\mathcal A$ is symmetric and traceless, so $\mathcal A^{\rm STF}=\mathcal A$. To apply the results of the previous sections, which assume a source that is stationary outside a
finite time interval, we multiply the time-dependent part of~\eqref{eq:QBH} by a smooth function that equals one during a steady phase of duration $t_e$ and vanishes before and after it. The
moment then coincides with that of~\cite{BH} during the steady phase, and the result for an
indefinitely radiating binary is recovered in the limit $ t_e\to\infty$.

During the steady phase, since every term of $\mathcal R_{ab}=\partial_t(\partial_t-H)(\partial_t-2H)Q^{(\rho)}_{ab}$ has at least one
time derivative, the constant part drops out and
\begin{align}
\mathcal R_{ab}={\rm Re}\big[2i\Omega(2i\Omega-H)(2i\Omega-2H)\,\mathcal A_{ab}\,e^{2i\Omega t}\big].
\end{align}
Since $\mathcal A_{ab}\mathcal A_{cd}\delta^{ac}\delta^{bd}=0$, a simple calculation yields
\begin{align}
\mathcal R^{\rm STF}_{ab}\mathcal R^{\rm STF}_{cd}\,\delta^{ac}\delta^{bd}
=8\,\Omega^2(4\Omega^2+H^2)(\Omega^2+H^2)\,\mu^2R_*^4.
\end{align}
The STF integrand of the ABK formula is therefore constant in time, and gives
\begin{align}\label{eq:PBH}
P^{\rm ABK}&=\frac15\,\mathcal R^{\rm STF}_{ab}\mathcal R^{\rm STF}_{cd}\,\delta^{ac}\delta^{bd}
=\frac{32}{5}\,\mu^2R_*^4\,\Omega^6\Big(1+\frac{H^2}{4\Omega^2}\Big)\Big(1+\frac{H^2}{\Omega^2}\Big)\nonumber\\
&=\frac{32}{5}\,\mu^2R_*^4\,\Omega^6\Big(1+\frac{5}{12}\frac{\Lambda}{\Omega^2}+\frac{1}{36}\frac{\Lambda^2}{\Omega^4}\Big).
\end{align}
During the steady phase this is the instantaneous power through $\mathcal I^+$. It coincides exactly with
the result of Bonga and Hazboun~\cite{BH}, obtained there by extracting the TT part through the
solution of Poisson equations. For $\Lambda\to0$ it reduces to the standard result
$\frac{32}{5}\mu^2R_*^4\Omega^6$. As we now show, it is also the average power radiated through
both $\mathcal H$ and $\mathcal I^+$ by the switched binary.

Indeed, since $\mathcal R_{ab}$ and $\mathcal C_{ab}$ vanish for a stationary quadrupole, the switched
binary is a source of the type considered throughout this paper, and both the ABK and the horizon
formulas apply. During the steady phase both STF integrands are constant, and the switching phases
contribute only terms that do not grow with $t_e$. Denoting by $E^{\rm ABK}_T(t_e)$ and
$E^{\rm DRLS}_T(t_e)$ the total energies~\eqref{eq:EABK} and~\eqref{DRLS} radiated by the switched
binary through $\mathcal I^+$ and $\mathcal H$, respectively, we therefore have
\begin{align}
\lim_{t_e\to\infty}\frac{E^{\rm ABK}_T(t_e)}{t_e}=\lim_{t_e\to\infty}\frac{E^{\rm DRLS}_T(t_e)}{t_e}=P^{\rm ABK},
\end{align}
with $P^{\rm ABK}$ given by~\eqref{eq:PBH}: the average power radiated through the horizon and through
$\mathcal I^+$ coincides with the result of Bonga and Hazboun. In fact, during the steady phase the two
STF integrands agree at every instant: by~\eqref{eq:Pdiff} they differ by $dS/dt$, and for the circular
binary $S$ is constant in time. One finds
\begin{align}
S=\frac{24H}{5}\,\mu^2R_*^4\,\Omega^2\big(2\Omega^2+H^2\big),
\end{align}
which is constant during the steady phase; it builds up when the binary starts to radiate and returns
to zero after the binary has stopped radiating.

\section{Discussion and conclusions}\label{sec:summary}

Three different approaches are available for computing the energy flux of a time-dependent
compact source in de Sitter spacetime. They rest on conceptually different constructions: two of
them use the cosmological horizon as the counterpart of the null boundary of Minkowski spacetime,
while the third uses future infinity $\mathcal I^+$, which is spacelike for $\Lambda>0$. The DRL formula on
the horizon was originally derived only to linear order in the Hubble parameter $H$. In this
paper we completed its derivation to all orders in $H$, obtaining what we call the DRLS formula. The key
ingredients are the contributions of the vector and scalar parts of the perturbation, $\chi_a$ and
$\chi_{\eta\eta}$, which enter the shear of the horizon through the gauge vector and which we evaluated
directly from the retarded solutions, and the use of the Raychaudhuri equation to show that the
expansion vanishes at linear order. For the mass quadrupole the result takes the strikingly simple local form
$\mathcal C^{(\rho)}_{ab}=\partial_t(\partial_t+H)(\partial_t+2H)Q^{(\rho)}_{ab}$, which differs from the ABK radiation field at $\mathcal I^+$
only by the sign of $H$; the corresponding total energy agrees with that obtained
in~\cite{Trzebiatowski}.

With this result, three quadrupole formulas valid to all orders in $H$ are available, and the natural question is
whether they are equivalent, as one would expect from the symplectic framework together with the
assumption of no incoming radiation. We have shown that they are, in the mass sector: the HV result coincides with the ABK power, and
the power through the horizon obtained from the DRLS formula differs from it only by a total time
derivative, so that all three formulas give exactly the same total radiated energy, to all orders
in $H$. The pressure contributions are
suppressed by $\text{v}^2$ relative to the mass terms and lie beyond the $\mathcal O(\text{v})$ accuracy of the
approximation; moreover, they are not fully captured by any of the three formulas, since terms of
the same order arise from higher moments of the source that are neglected in all of them.

A related question concerns the notion of radiative degrees of freedom. It has been emphasized
that these should be identified with the transverse-traceless (TT) part of the radiation field,
defined through the standard irreducible decomposition. At the same time, it has remained unclear
why the genuinely different notions of the TT part and of the local tt projection lead to the same
radiated power in the explicit examples studied so far, such as binary systems on circular and
elliptic orbits. We answered this question using a technique standard in the cosmological
gravitational-wave literature: we Fourier transform the radiation field, extract its TT part in
momentum space by an algebraic projection, which is the same operator that defines the tt part in
position space, and transform back. The resulting TT field differs pointwise from the tt-projected
fields of the HV and DRLS formulas, but after integration over the sphere all of them yield the
same total flux. The agreement found for binary systems is therefore neither a coincidence nor a
consequence of the symmetry of the examples considered: at quadrupole order, the two notions
 give the same total radiated energy, although they differ in the angular distribution of the flux,
and the equivalence need not extend to higher multipoles.

Although the total radiated energies through the cosmological horizon and through $\mathcal I^+$
coincide, the instantaneous powers differ by a total time derivative, which integrates to zero for a
source that is stationary outside a finite time interval. This difference depends on the choice of
flux density, reflecting the freedom to add total derivatives to local flux densities; the shear-based
density used here is geometrically distinguished by governing the focusing of the horizon generators.

Finally, the formulas written in terms of the symmetric trace-free part of the radiation field
provide a particularly simple way of computing the power radiated by specific sources. For the
circular binary considered by Bonga and Hazboun, they reproduce the exact  power in a few
lines, without extracting the TT part or solving Poisson equations; moreover, since $S$ is constant during the steady phase, the powers through the horizon and at
$\mathcal I^+$ coincide at every instant. A complete treatment of the pressure contributions, which requires a
consistent first post-Newtonian extension on both the horizon and $\mathcal I^+$, is left for future
work.

\vspace{3mm}

\noindent\textbf{Acknowledgements:} This research was supported by the Polish National Science Centre grant \emph{Horizons and gravitational radiation} No. 2021/43/B/ST2/02950.

\vspace{2mm}

\noindent\textbf{AI disclosure}: Over the course of this work, we discussed our methodological choices with Claude Opus and used it to correct grammar and improve the language of the manuscript. The authors take full responsibility for all content.

\appendix 
\section*{Appendix}

In this appendix we provide technical details omitted from the main text for clarity. We show that $\mathcal L_T\gamma_{\alpha\beta}$ vanishes at late times as a consequence of the stationarity of the source and
compute the angular integral~\eqref{eq:Lambdaavg} of ${\Lambda_{ab}}^{cd}$.

\section{Stationarity of the source at late times}\label{apA}
We assume that the source is stationary outside a finite time interval, $\mathcal L_TT_{\mu\nu}=0$, and show
that the retarded perturbation is then stationary at late times, $\mathcal L_T\gamma_{\mu\nu}=0$. Since
$\bar\gamma_{\alpha\beta}=a^2\bar\chi_{\alpha\beta}$, and since in the chart $(\eta,x^a)$ one has $T(a)=Ha$ and $\partial_\mu T^\rho=-H\delta^\rho_\mu$,
\begin{align}
\mathcal L_T\bar\gamma_{\alpha\beta}=2Ha^2\bar\chi_{\alpha\beta}+a^2\big(T^\mu\partial_\mu\bar\chi_{\alpha\beta}-2H\bar\chi_{\alpha\beta}\big)
=a^2\,T^\mu\partial_\mu\bar\chi_{\alpha\beta},
\end{align}
so it suffices to show that $T^\mu\partial_\mu$ annihilates the components $\tilde\chi$, $\chi_a$ and $\chi_{ab}$ at
late times. The first two are given by retarded integrals of the same form
\begin{align}
\tilde \chi(\eta,\vec{x})
&=
4\eta\int d^3{x}'\,
\frac{1}{|\vec{x}-\vec{x}'|\eta_\text{Ret}} \mathcal{\tilde T}(\eta_\text{Ret},\vec x'),\nonumber\\
 \chi_a(\eta,\vec{x})
&=
4\eta\int d^3{x}'\,
\frac{1}{|\vec{x}-\vec{x}'|\eta_\text{Ret}} \mathcal{T}_a(\eta_\text{Ret},\vec x'),
\end{align}
we focus on $\chi_a$; the argument for $\tilde \chi$ is analogous. Consider the identities
\begin{align}
\partial_aR=\frac{x_a-x'_a}{R}\qquad
\partial_{a'}\eta_{\rm Ret}=\frac{x_a-x'_a}{R},\qquad
x^b(x_b-x'_b)=R^2+x'^b(x_b-x'_b),
\end{align}
where $R:=|\vec x-\vec x'|$ and $\partial_{a'}:=\partial/\partial x'^a$. Denote by $\partial_1$ and $\partial_{2,b}$ the derivatives of
$\mathcal T_a$ with respect to its first and second argument. Acting with
$T^\mu\partial_\mu=-H(\eta\partial_\eta+x^b\partial_b)$ on the field point, with $\vec x'$ fixed, gives
\begin{align}
(\eta\partial_\eta+x^b\partial_b)\,\eta_{\rm Ret}&=\eta-\frac{x^b(x_b-x'_b)}{R}
=\eta_{\rm Ret}-\frac{x'^b(x_b-x'_b)}{R},\\
(\eta\partial_\eta+x^b\partial_b)\frac{1}{R\,\eta_{\rm Ret}}
&=-\frac{1}{R\,\eta_{\rm Ret}}\Big(\frac{\eta}{\eta_{\rm Ret}}+\frac{x^b(x_b-x'_b)}{R^2}-\frac{x^b(x_b-x'_b)}{R\,\eta_{\rm Ret}}\Big)\nonumber\\
&=-\frac{1}{R\,\eta_{\rm Ret}}\Big(2+\frac{x'^b(x_b-x'_b)}{R}\Big(\frac1R-\frac{1}{\eta_{\rm Ret}}\Big)\Big),
\end{align}
and therefore
\begin{align}
T^\mu\partial_\mu\chi_a
=-4H\eta\int d^3 x'\,\frac{1}{R\,\eta_{\rm Ret}}\Big[&\Big(-1-\frac{x'^b(x_b-x'_b)}{R}\Big(\frac1R-\frac{1}{\eta_{\rm Ret}}\Big)\Big)\mathcal T_a\nonumber\\
&+\Big(\eta_{\rm Ret}-\frac{x'^b(x_b-x'_b)}{R}\Big)\partial_1\mathcal T_a\Big].
\end{align}
On the other hand, since
$\partial_{b'}\frac{1}{R\,\eta_{\rm Ret}}=\frac{1}{R\,\eta_{\rm Ret}}\,\frac{x_b-x'_b}{R}\big(\frac1R-\frac{1}{\eta_{\rm Ret}}\big)$,
\begin{align}
\partial_{b'}\Big(\frac{x'^b}{R\,\eta_{\rm Ret}}\,\mathcal T_a\Big)
=\frac{1}{R\,\eta_{\rm Ret}}\Big[&3\mathcal T_a+\frac{x'^b(x_b-x'_b)}{R}\Big(\frac1R-\frac{1}{\eta_{\rm Ret}}\Big)\mathcal T_a\nonumber\\
&+\frac{x'^b(x_b-x'_b)}{R}\,\partial_1\mathcal T_a+x'^b\partial_{2,b}\mathcal T_a\Big].
\end{align}
Adding the two expressions, all terms proportional to $x'^b(x_b-x'_b)$ cancel, and we obtain
\begin{align}
T^\mu\partial_\mu\chi_a
&=-4H\eta\int d^3 x'\,\frac{1}{R\,\eta_{\rm Ret}}\big(\eta_{\rm Ret}\,\partial_1+x'^b\partial_{2,b}+2\big)\mathcal T_a
+4H\eta\int d^3 x'\,\partial_{b'}\Big(\frac{x'^b}{R\,\eta_{\rm Ret}}\,\mathcal T_a\Big)\nonumber\\
&=4\eta\int d^3 x'\,\frac{(\mathcal L_TT)_{\eta a}(\eta_{\rm Ret},\vec x')}{R\,\eta_{\rm Ret}}
+4H\eta\int d^3 x'\,\partial_{b'}\Big(\frac{x'^b}{R\,\eta_{\rm Ret}}\,\mathcal T_a(\eta_{\rm Ret},\vec x')\Big),
\end{align}
where $(\mathcal L_TT)_{\eta a}=-H\big(\eta'\partial_{\eta'}+x'^b\partial_{b'}+2\big)T_{\eta a}$ is evaluated at the source point
$(\eta_{\rm Ret},\vec x')$. The second term is the integral of a total divergence; it vanishes by Gauss's
theorem, since the source has compact support and the integrand is regular on it ($R>0$,
$\eta_{\rm Ret}<0$). The first term vanishes at all points whose past light cone meets the source only
after it has become stationary.

For $\chi_{ab}$, only its restriction to $\mathcal H$ is needed. Evaluating the leading-order solution~\eqref{solutionRet}
on $\mathcal H$ gives
\begin{align}
\hat\chi_{ab}={}&2H\Big(\partial_t^2Q^{(\rho)}_{ab}-H\,\partial_tQ^{(\rho)}_{ab}-2H^2Q^{(\rho)}_{ab}+H\,\partial_tQ^{(p)}_{ab}
+H^2Q^{(p)}_{ab}\Big)(t_{\rm ret})\nonumber\\
&+2H\Big[2H^2Q^{(\rho)}_{ab}-H^2Q^{(p)}_{ab}\Big](-\infty).
\end{align}
Since $T^\mu$ acts on functions of the retarded time as $\partial_t$, and annihilates the constant term,
$T^\mu\partial_\mu\hat\chi_{ab}$ contains only time derivatives of the moments, and therefore vanishes at late
times, once the source has become stationary. Consequently, $\mathcal{L}_T\bar\gamma_{\alpha\beta}$ vanishes, which is equivalent to the vanishing of $\mathcal{L}_T\gamma_{\alpha\beta}$.

\section{Angular integral of $\Lambda_{ab}{}^{cd}$}\label{apB}
Recall that the projection operator is
\begin{align}
\Lambda_{ab}{}^{cd}=\tfrac12\big(P_a{}^cP_b{}^d+P_a{}^dP_b{}^c\big)-\tfrac12P_{ab}P^{cd},\qquad
P_{ab}=\delta_{ab}-\hat n_a\hat n_b,
\end{align}
and $\hat n$ is a unit vector. Expanding the products gives
\begin{align}
\Lambda_{ab}{}^{cd}
={}&\tfrac12(\delta_a^c-\hat n_a\hat n^c)(\delta_b^d-\hat n_b\hat n^d)+\tfrac12(\delta_a^d-\hat n_a\hat n^d)(\delta_b^c-\hat n_b\hat n^c)
-\tfrac12(\delta_{ab}-\hat n_a\hat n_b)(\delta^{cd}-\hat n^c\hat n^d)\nonumber\\
={}&\delta^c_{(a}\delta^d_{b)}-\tfrac12\delta_{ab}\delta^{cd}+\tfrac12\hat n_a\hat n_b\hat n^c\hat n^d
-2\,\delta^{(c}_{(a}\hat n_{b)}\hat n^{d)}+\tfrac12\delta_{ab}\hat n^c\hat n^d+\tfrac12\delta^{cd}\hat n_a\hat n_b .
\end{align}
By rotational invariance, $\oint d\Omega\,\hat n_a\hat n_b=\frac{4\pi}{3}\delta_{ab}$ and
$\oint d\Omega\,\hat n_a\hat n_b\hat n_c\hat n_d=\frac{4\pi}{15}(\delta_{ab}\delta_{cd}+\delta_{ac}\delta_{bd}+\delta_{ad}\delta_{bc})$, the
coefficients being fixed by taking traces. Hence each type of term integrates to
\begin{align}
\oint d\Omega\,\delta^c_{(a}\delta^d_{b)}&=4\pi\,\delta^c_{(a}\delta^d_{b)},&
\oint d\Omega\,\delta^{(c}_{(a}\hat n_{b)}\hat n^{d)}&=\frac{4\pi}{3}\,\delta^c_{(a}\delta^d_{b)},\nonumber\\
\oint d\Omega\,\delta_{ab}\hat n^c\hat n^d&=\frac{4\pi}{3}\,\delta_{ab}\delta^{cd},&
\oint d\Omega\,\hat n_a\hat n_b\hat n^c\hat n^d&=\frac{4\pi}{15}\Big(\delta_{ab}\delta^{cd}+2\,\delta^c_{(a}\delta^d_{b)}\Big).
\end{align}
Putting everything together,
\begin{align}
\oint d\Omega\,\Lambda_{ab}{}^{cd}
&=\Big(4\pi+\frac{4\pi}{15}-\frac{8\pi}{3}\Big)\delta^c_{(a}\delta^d_{b)}
+\Big(-2\pi+\frac{2\pi}{15}+\frac{4\pi}{3}\Big)\delta_{ab}\delta^{cd}
=\frac{8\pi}{5}\Big(\delta^c_{(a}\delta^d_{b)}-\frac13\,\delta_{ab}\delta^{cd}\Big).
\end{align}

\vspace{5mm}

\bibliography{bibliography}

\end{document}